\documentclass[twocolumn,floats,floatfix,showpacs,prd,superscriptaddress,longbibliography,nofootinbib]{revtex4-2}

\usepackage[utf8]{inputenc}

\usepackage{graphicx,epsfig}
\usepackage{amssymb,amsmath,amsthm,amsfonts}
\usepackage{bm}
\usepackage[dvipsnames]{xcolor}
\usepackage{url}
\usepackage[inline]{enumitem}
\usepackage{dsfont}
\usepackage{float}
\usepackage{placeins}
\usepackage[T1]{fontenc}
\usepackage{mathrsfs}
\usepackage{anyfontsize}
\usepackage{xspace}
\usepackage{tensor}
\usepackage{microtype}
\usepackage{tikz}
\usetikzlibrary{positioning}
\usepackage{acronym}
\usepackage{comment}
\usepackage{pifont}
\usepackage[linktocpage]{hyperref}
\usepackage{accents}
\usepackage[normalem]{ulem}
\usepackage{bbding}
\usepackage{tikz}
\usetikzlibrary{calc}

\def\newacronym#1#2#3{\gdef#1{\gdef#1{#2\xspace}#3 (#2)\xspace}}
\newacronym{\BSSN}{BSSN}{Baumgarte-Shapiro-Shibata-Nakamura}
\def\bh#1{black hole#1 (BH#1)\gdef\bh{BH}}
\def\QBS#1{quasibound state#1 (QBS#1)\gdef\QBS{QBS}}
\newacronym{\GR}{GR}{General Relativity}
\newacronym{\LVK}{LVK}{LIGO-Virgo-KAGRA}
\newacronym{\sGB}{sGB}{scalar Gauss--Bonnet}

\def\Canuda{\textsc{Canuda}\xspace}

\def\CanudasGB{\texttt{Canuda\_dec\_EdGB}\xspace}
\def\ETK{\textsc{Einstein Toolkit}\xspace}
\def\Carpet{\textsc{Carpet}\xspace}

\def\dif{\textrm{d}}
\def\p{\partial}

\def\rBL{r_{\rm{BL}}}
\def\rBLp{r_{\rm{BL,+}}}
\def\rBLm{r_{\rm{BL,-}}}
\def\rBLpm{r_{\rm{BL,\pm}}}
\def\rex{r_{\rm{ex}}}

\def\Vph{V({\rm \Phi})}

\def\fph{f({\rm \Phi})}

\def\aGB{\alpha_{\rm GB}}
\def\aGBh{\hat{\alpha}_{\rm{GB}}}
\def\RGB{\mathcal{G}}
\def\Lie{\mathcal{L}}

\def\F{\mathcal{F}}

\def\M{\mathrm{M}}
\def\tgam{\tilde{\gamma}}
\def\tGam{\tilde{\Gamma}}

\def\tA{\tilde{A}}
\def\tD{\tilde{D}}

\newcounter{run}
\begin{document}

\title{Dynamic growth and formation of massive scalar hair in scalar Gauss--Bonnet gravity}

\author{Noora Ghadiri}\email{noorarg2@illinois.edu}
\affiliation{The Grainger College of Engineering,
Department of Physics and Illinois Center for Advanced Studies of the Universe, University of Illinois Urbana-Champaign, Urbana, Illinois 61801, USA}

\author{Chloe Richards}
\email{richards4@kenyon.edu}
\affiliation{Department of Physics, Kenyon College, 201 N College Rd, Gambier, Ohio 43022, USA}
\affiliation{Center for Cosmology and AstroParticle Physics (CCAPP) and Department of Physics, The Ohio State University, Columbus, Ohio 43210, USA}

\author{Helvi Witek}\email{hwitek@illinois.edu}
\affiliation{The Grainger College of Engineering,
Department of Physics and Illinois Center for Advanced Studies of the Universe, University of Illinois Urbana-Champaign, Urbana, Illinois 61801, USA}
\affiliation{Center for AstroPhysical Surveys, National Center for Supercomputing Applications, University of Illinois Urbana-Champaign, Urbana, Illinois, 61801, USA}

\begin{abstract}
We investigate the formation of massive scalar field condensates  nonminimally coupled to  gravity through the Gauss--Bonnet invariant around rotating black holes.
Therefore, we present a suite of numerical relativity simulations in the decoupling approximation across a range of scalar field masses and black-hole spins.
We examine how the massive scalar field modifies the typical Gauss--Bonnet hair and analyze its late-time behavior.
We observe the formation of long-lived, oscillating Gauss--Bonnet ``hair,''
and find that its frequency is given by the scalar's mass parameter and its amplitude is inversely proportional to it.
We see that the scalar mass tends to confine the stationary component of the hair closer to the hole;
outside this region the hair transitions to an oscillating phase.
The massive scalar field exhibits four types of behavior:
(i) for very small masses, the scalar hair follows a radial fall-off similar to that in massless scalar Gauss--Bonnet gravity;
(ii) for small masses, the scalar multipoles are well described by an intermediate-time, oscillating power-law;
(iii) for intermediate masses, we observe the formation of massive quasibound states whose evolution exhibits beating patterns;
and (iv) for large masses, the scalar multipoles follow a late-time, oscillating power-law tail, $\Phi\propto t^{-5/6}\sin(\mu t)$.
The latter has the same universal exponent as found previously for different types of massive perturbations on four-dimensional, asymptotically flat black-hole solutions in General Relativity.
Here, we find the same universal behavior but in massive scalar Gauss--Bonnet gravity.
\end{abstract}
\maketitle
\tableofcontents

\section{Introduction}\label{sec:intro}

The spacetime around \bh{s} provides a highly relativistic setting for testing \GR{} and possible extensions thereof. Direct detections of gravitational waves from binary \bh{} mergers~\cite{LIGOScientific:2016aoc} has opened a new way to test \GR{}~\cite{Berti:2015itd,Yunes:2025xwp}.
In \GR, \bh{} no-hair theorems imply that stationary, isolated \bh{s} in four dimensional and asymptotically flat spacetimes are characterized by only their mass and spin~\cite{Israel:1967wq,
Carter:1971zc,Robinson:1975bv,Bekenstein:1995un}.
Related work on scalar fields further shows that, under appropriate assumptions, stationary \bh{s} in \GR{} and in simple extensions thereof cannot carry an independent (massless) scalar charge~\cite{Bekenstein:1972ky,Sotiriou:2011dz}.

This picture can change 
when the assumptions of the no-hair theorems are violated. 
Scalar fields are especially useful in this context, as they appear in many extensions of \GR and can leave nontrivial structure around \bh{s}~\cite{Herdeiro:2015waa}.
The ringdown signal is especially relevant in this context, since it is tied to the spectrum of \bh{} perturbations and provides a natural way to test the Kerr 
hypothesis~\cite{Berti:2025hly}.

A well studied example is \sGB gravity, in which a scalar field is nonminimally coupled to curvature through the Gauss--Bonnet invariant. 
A linear or exponential coupling to curvature yields a nontrivial source for the scalar field and, thus, allows \bh{s} to support scalar hair~\cite{Kanti:1995vq,Sotiriou:2013qea,Antoniou:2017acq};
such solutions have been constructed for nonrotating~\cite{Yunes:2011we,Sotiriou:2014pfa},
slowly rotating~\cite{Pani:2011gy, 
Ayzenberg:2014aka,Maselli:2015tta}
and rapidly rotating \bh{s}~\cite{Kleihaus:2015aje,Lam:2025elw}.
A quadratic coupling function enlarges the solution space to contain both \GR and scalarized \bh{s}~\cite{Silva:2017uqg,Doneva:2017bvd},
including spin-induced scalarization of rotating \bh{s}~\cite{Dima:2020yac,Herdeiro:2020wei,Berti:2020kgk};
see Ref.~\cite{Doneva:2022ewd} for a review.

Beyond the existence of these solutions, one may ask if and how such scalar hair develops dynamically.
Numerical evolutions have shown that scalar hair can indeed grow and approach a stationary configuration around isolated \bh{s} and in gravitational collapse~\cite{Benkel:2016rlz,Ripley:2019irj,HegadeKR:2022xij}. 

In recent years, there has been tremendous progress in studying the dynamics of binary \bh{} coalescences in \sGB{} gravity.
This covers the inspiral with post-Newtonian computations~\cite{Yagi:2011xp,Shiralilou:2021mfl,Julie:2022huo},
early numerical simulations of the merger in the decoupling approximation~\cite{Witek:2018dmd,Okounkova:2020rqw},
new dynamical processes like (de-) scalarization in mergers~\cite{Silva:2020omi} or hyperbolic encounters~\cite{Pardoe:2026tcg},
and self-consistent numerical relativity simulations of the full theory~\cite{East:2021bqk,Corman:2022xqg,Doneva:2023oww,Nee:2024bur,Corman:2025wun,AresteSalo:2025sxc,Lara:2026xcs}.
Because \sGB theories modify the structure and radiation of compact objects, they have also been studied as targets for current and future observational tests of gravity~\cite{Carson:2020ter,Silva:2022srr,Perkins:2021mhb}.

A separate direction is the study of massive scalar fields around \bh{s}. In this case, the mass term changes the propagation of the field and can trap it near the \bh{.} 
Thus, 
massive scalar fields can form long lived \QBS{s} with oscillation frequencies set by the scalar mass
through 
trapping of modes~\cite{Witek:2012tr,Barranco:2013rua,Barranco:2017aes,Okawa:2014nda},
accretion~\cite{Hui:2019aqm,Bamber:2020bpu},
or the superradiant instability~\cite{Detweiler:1980uk,Dolan:2007mj,Fu:2025ztk,Brito:2015oca}.
These processes are particularly relevant when the field's wavelength is comparable to the \bh{'s} horizon radius.
This is the case for
wavelike dark matter candidates~\cite{Hui:2016ltb} 
and, more generally, for ultra-light, axion-like particles~\cite{Arvanitaki:2009fg,Arvanitaki:2010sy}.
In compact binary mergers, a dense environment composed of ultra-light scalars modifies the late-time dynamics and causes a phase shift of the gravitational-wave signal~\cite{Bamber:2022pbs,Aurrekoetxea:2023jwk,Cheng:2025wac}.

It is therefore natural to ask what happens when both ``ingredients'' are present,
as is the case for a  massive scalar field nonminimally coupled to gravity through the Gauss--Bonnet invariant~\footnote{Massive scalar hair and long-lived \QBS{} have also been investigated in dynamical Chern-Simons gravity~\cite{Macedo:2018txb,Alexander:2022avt,Richards:2023xsr}. 
}.
\bh{} solutions in massive \sGB{} gravity have been constructed in Refs.~\cite{Doneva:2019vuh,vanGemeren:2024bzf}.
Their quasinormal mode spectrum was studied recently~\cite{Lui:2026osx}.
The dynamics of binary \bh{} coalescences in massive \sGB{} gravity have been computed in the  
post-Newtonian approximation~\cite{vanGemeren:2026yda, Wu:2026kln} and, for the merger, in numerical relativity \cite{Shum:2026mgh}.

Our work is complementary to these studies, as we investigate the dynamical formation, growth, and subsequent evolution of massive scalar hair 
around single \bh{s} in \sGB{} gravity
to deepen our understanding of the late-time behavior of such configurations.
Working in the decoupling approximation, we evolve a massive scalar field in \sGB{} gravity on a fixed Kerr background
employing the \Canuda code~\cite{witek_helvi_2023_7791842} and an extension of its \CanudasGB thorns~\cite{Witek:2018dmd,Silva:2020omi,CanudaEdGB_repo}.
This allows us to distinguish the formation of scalar hair sourced by the curvature from the long-lived oscillatory response associated with the scalar mass.
We study how the scalar mass affects the growth and evolution of the hair sourced by the Gauss--Bonnet invariant,
and we examine how the \bh{} spin influences the relative strength of the excited modes.

This paper is organized as follows. In Sec.~\ref{sec:TheoreticalFramework}, 
we introduce the massive \sGB model, the decoupling approximation, and the scalar-field evolution equations. In Sec.~\ref{sec:numerical setup}, we describe the numerical setup and the simulations used in this work. In Sec.~\ref{sec:results}, we present the numerical results and analyze the effects of the scalar mass, the Gauss--Bonnet source, and the 
\bh{} spin on the scalar field.
We conclude in Sec.~\ref{sec:conclusion}. 

Throughout this paper, we use geometric units with $G=c=1$ and the $(-,+,+,+)$ metric signature.
Spacetime indices are denoted by $a,b,c,\ldots$, while spatial indices are denoted by $i,j,k,\ldots$.

\section{Theoretical framework} 
\label{sec:TheoreticalFramework}
\subsection{Action and equations of motion}
\label{ssec:Action}
In \sGB{} gravity a real scalar field, $\Phi$, is nonminimally coupled to gravity.
The action is given by
\begin{align}
\label{eq:Action_sGB}
S & = \frac{1}{16\pi}  \int \dif^4 x \sqrt{-g}
    \left[ R + \frac{\aGB}{4}\fph\,\RGB
        - \frac{1}{2}(\nabla\Phi)^2 
    - \Vph \right]
\,,
\end{align}
where $g=\det(g_{\mu\nu})$ is the determinant of the spacetime metric $g_{\mu\nu}$,
$R$ is the four-dimensional Ricci scalar, 
$\aGB$ is the dimensionful coupling constant with $[\aGB]=[L]^2$,
$(\nabla\Phi)^2 = g^{ab} \nabla_a\Phi \nabla_b\Phi$ is the kinetic term of the scalar,
$\Vph$ is its potential 
and $\fph$ denotes the coupling function between the scalar and the Gauss--Bonnet invariant
\begin{align}
\label{eq:GBInvariant}
\RGB & = R^2 - 4 R_{ab}R^{ab} + R_{abcd}R^{abcd}
\,.
\end{align}
Here, $R_{abcd}$ and $R_{ab}$ denote the four-dimensional  Riemann and Ricci tensors.
Throughout this paper, we consider a linear coupling function and a massive potential,
\begin{subequations}
\label{eq:ModelSelection}
\begin{align}
\label{eq:LinearCoupling}
    \fph &= \Phi 
\,, \\
\label{eq:MassPotential}
    \Vph &= \frac{1}{2}\mu^2\Phi^2
\,,
\end{align}
\end{subequations}
where $\mu=m_{\rm{S}}/\hbar$
is the mass parameter of the scalar field with mass $m_{\rm{S}}$
and has dimensions $[\mu]=[1/L]$.
Given the linear coupling in Eq.~\eqref{eq:LinearCoupling},  
we expect the formation of
axisymmetric scalar hair, as is the case in shift-symmetric \sGB gravity when $\Vph=0$~\cite{Benkel:2016rlz,Ripley:2019irj,HegadeKR:2022xij}.
On the other hand, due to the massive potential in Eq.~\eqref{eq:MassPotential},
we also anticipate the formation of a 
\QBS{} for nonaxisymmetric scalar modes as is the case for massive scalar fields 
when $\aGB=0$~\cite{Detweiler:1980uk,Dolan:2007mj}.
\bh{} solutions in massive \sGB{} gravity have been constructed in Refs.~\cite{vanGemeren:2024bzf,Doneva:2019vuh}.

We focus on mass parameters such that the scalar's  Compton wavelength, $\lambda_{\rm C}$, 
is comparable to the \bh{'s} size as 
determined by the radius, $r_{+}$, of its event horizon,
\begin{align}
\label{eq:MmuRatio}
\frac{r_{+}}{\lambda_{\rm C}} & \sim \M\mu 
    \sim 10^{10} \left(\frac{\M}{\M_{\odot}}\right) \left(\frac{m_{\rm{S}}}{\rm{eV}/c^2} \right)
\sim\mathcal{O}(1)
\,,
\end{align}
where $\M$ is the \bh{'s} mass.
Given this relationship,
scalar fields with masses 
$10^{-21}{\rm{eV}} \lesssim m_{\rm{S}} \lesssim  10^{-10} {\rm{eV}}$
have Compton wavelengths on the scale of astrophysical \bh{s} with masses
$5\M_{\odot}\lesssim \M \lesssim 10^{10}\M_{\odot}$ and allow for long-lived \QBS{} configurations~\cite{Detweiler:1980uk,Dolan:2007mj}.

Varying the action in Eq.~\eqref{eq:Action_sGB} and applying the model choices in Eqs.~\eqref{eq:ModelSelection} gives
the equations of motion,
\begin{subequations}
\label{eq:Full4Deoms}
\begin{align}
\label{eq:Full4DeomsMetric}
    R_{ab} - \frac{1}{2}g_{ab}R 
    & =\frac{1}{2}T^{\rm eff}_{ab} 
\,, \\
\label{eq:Full4DeomsScalar}
    \Box\Phi - \mu^2\Phi 
    & = - \frac{\aGB}{4}\RGB
\,,
\end{align}
\end{subequations}
where $\Box := g^{ab}\nabla_a\nabla_b$ is the d’Alembertian and 
$T^{\rm eff}_{ab}$ is the effective energy-momentum tensor,
\begin{align}
\label{eq:Tmneff}
T^{\rm eff}_{ab} & = 
    \nabla_a\Phi\nabla_b\Phi
    - \frac{1}{2} g_{ab} \left((\nabla\Phi)^2 + \mu^{2} \Phi^{2}\right)
    - 2 \aGB C_{ab}
\,.
\end{align}
The first two terms describe the canonical energy-momentum tensor of the massive scalar field, 
while the C-tensor contains the corrections to \GR{} given by
\begin{align}
\label{eq:Ctensor}   
C_{ab} & = R_{acbd} \F^{cd} + 2 R_{c(a} \F^{c}{}_{b)} - g_{ab} R_{cd} \F^{cd}
\nonumber\\ & \quad
    - G_{ab} \F - \frac{1}{2} R\, \F_{ab}
\,,
\end{align}
with $G_{ab}$ being the Einstein tensor, $\F_{ab} = \nabla_a\nabla_b \Phi$, and $\F = g^{ab}\F_{ab}$.

In this paper, we work in the decoupling approximation, i.e., 
we treat the scalar as a test field that is propagating on the background of a vacuum \GR{} solution.
In this approximation, Eqs.~\eqref{eq:Full4Deoms} reduce to
\begin{subequations}
\label{eq:4Deoms}
\begin{align}
\label{eq:4DeomsMetric}
R_{ab} - \frac{1}{2}g_{ab}R &= 0
\,, \\
\label{eq:4DeomsScalar}
\Box\Phi - \mu^2\Phi
& = - \frac{\aGB}{4}\RGB 
\,,
\end{align}
\end{subequations}
where all curvature and metric quantities are computed from the vacuum \GR{} background.
Finally, we define the dimensionless coupling constant 
$\aGBh=\aGB/{\M}^2$,
and Eq.~\eqref{eq:4DeomsScalar} becomes
\begin{align}
\label{eq:4DeomsScalarRescaled}
\Box\Phi - \mu^2\Phi + \frac{\aGBh {\M}^2}{4}\RGB & = 0
\,.
\end{align}

It is convenient to write the Gauss--Bonnet invariant
in terms of the Weyl tensor, $W_{abcd}$, and Eq.~\eqref{eq:GBInvariant} becomes
\begin{align}
\label{eq:GBInvariantInWeyl}
\RGB & = W_{abcd}W^{abcd} - 2R_{ab}R^{ab} + \frac{2}{3}R^2
\,.
\end{align}
In a vacuum \GR{} background, $R_{ab}=0$, it simplifies to
\begin{align}
\label{eq:GBInvariant_vacuum_Weyl}
\RGB & = W_{abcd}W^{abcd}
\,.
\end{align}
In the following subsections, we describe our setup of the background spacetime and then provide the time-evolution formulation of the scalar field.

\subsection{Background spacetime }
The simulations presented in this paper evolve the scalar field in the decoupling approximation on a 
single rotating \bh{.}
We describe the background spacetime by the Kerr solution and use quasi-isotropic coordinates in the numerical implementation. 
Details on the construction of the background metric 
as implemented in our code
can be found in Sec.~II~B of Ref.~\cite{Richards:2023xsr}.

For reference, the Kerr metric in Boyer--Lindquist coordinates $(t,\rBL,\theta,\phi)$ is
\begin{align}
\dif s^2 = & - \left(1 - \frac{2{\M}\rBL}{\Sigma} \right) \dif t^2
    - \frac{4 a {\M} \rBL \sin^2\theta}{\Sigma} \dif t \dif\phi
\nonumber\\ &
    + \frac{\Sigma}{\Delta} \dif \rBL^2
    + \Sigma \dif \theta^2
    + \frac{\mathcal{A}}{\Sigma} \sin^2\theta \dif\phi^2
\,,
\end{align}
where the metric functions are given by
\begin{subequations}
\label{eq:KerrBLMetricFunctions}
\begin{align}
\Delta & = (\rBL - \rBLp)(\rBL - \rBLm) 
\,, \\
\label{eq:KerrBLSigma}
\Sigma & = \rBL^2 + a^2 \cos^2\theta
\,, \\
\mathcal{A} & = (\rBL^2 + a^2)^2 - \Delta a^2 \sin^2\theta 
\,.
\end{align}
\end{subequations}
Here, ${\M}$ is the \bh{} mass, 
$a$ is its spin parameter
and 
\begin{align}
\label{eq:KerrBLHorizons}
\rBLpm &= {\M} \pm \sqrt{{\M}^2 - a^2} 
\,,
\end{align}
denotes the outer and inner horizon radii.
In the following, we will also denote the dimensionless spin parameter 
$\chi = a/\M = J/\M^{2}$,
where $J$ is the \bh{} angular momentum.

In the numerical implementation, we use quasi-isotropic coordinates $(t,r,\theta,\phi)$ 
with $r$ being the radial coordinate used in the code.
The Boyer--Lindquist and quasi-isotropic radial coordinates are related by~\cite{Liu:2009al},
\begin{align}   
\label{eq:BLvsKQIRadialCoordinate}
\rBL & = r \left( 1 + \frac{\rBLp}{4r} \right)^2
\,.
\end{align}
In this coordinate, the event horizon is located at $r_{+} = \rBLp / 4$.
For completeness, we write the Gauss--Bonnet invariant for the Kerr metric explicitly,
\begin{align} 
\label{eq:GBinvBLcoords}
\RGB & = \frac{48 \M^2}{\Sigma^6}
    \left(\rBL^2 - a^2 \cos^2\theta\right)
    \left[\Sigma^2 - 16 \rBL^2 a^2 \cos^2\theta\right]
\,,
\end{align}
where $\Sigma\equiv\Sigma(r,\theta)$ is given in Eq.~\eqref{eq:KerrBLSigma}.
This expression makes the spin and angular dependence of the Gauss--Bonnet invariant, which sources the scalar field, explicit and helps interpreting the field's mode structure.
In particular, we see that the Gauss--Bonnet invariant depends only on $(r,\theta)$, is axisymmetric 
and, thus, sources only axisymmetric ($m=0$) multipoles of the scalar field.

\subsection{Approximate scalar field solution}
In this work we investigate how the nonminimal coupling to gravity affects a massive scalar field,
and how the massive potential affects the hair in \sGB{} gravity.
\bh{} solutions in massive \sGB{} gravity have been computed and their properties analyzed in Refs.~\cite{vanGemeren:2024bzf,Doneva:2019vuh}.
Here, we concentrate on the scalar's evolution on a \GR{} background
which exhibits features of both,
solutions to the \sGB equation and
to the Klein-Gordon equation.
To guide our analysis, we briefly summarize characteristics of each.

\subsubsection{Hair in scalar Gauss--Bonnet gravity}
We first summarize the scalar field solution in shift-symmetric \sGB{} gravity which has been constructed analytically in the small-coupling ($\aGBh\ll1$) and small-spin ($a/{\M}\ll 1$) approximation for massless scalar fields.
In this subsection, we employ
the dimensionless \bh{} spin parameter
$\chi \equiv a/{\M}$ for compactness
and focus on the leading-order contributions to the field.

This approximate solution can be expressed in terms of 
spherical harmonics $Y_{lm}(\theta,\phi)$
(see Eqs.~(39), (40), (46) and~(47)
in Ref.~\cite{Richards:2025ows} for the full expessions),
\begin{align}
\label{eq:sGB_hair_solution}
\Phi &\simeq \sqrt{16\pi} \left[ \Phi_{00}(r)\,Y_{00} + \Phi_{20}(r)\, Y_{20} + \dots \right]
\,,
\end{align}
where
\begin{subequations}
\begin{align}
\label{eq:sGB_hair_Phi00}
\Phi_{00} &= \aGBh \left[ \varphi_{0}
- \chi^{2} \left( \varphi_{1} + \tfrac{1}{3} \varphi_{2}\right) \right]
+ \mathcal{O}(\aGBh \chi^{4}) 
\,, \\
\label{eq:sGB_hair_Phi20}
\Phi_{20} &= - \frac{2}{3\sqrt{5}}\,\aGBh\, \chi^2 \varphi_{2}
+ \mathcal{O}(\aGBh \chi^{4})
\,.
\end{align}
\end{subequations}
Here, we neglect terms of order
$\mathcal{O}(\aGBh\chi^{6})$ and $\mathcal{O}({\aGBh}^2)$,
and introduce
\begin{subequations}
\label{eq:IDDilatonHair_varphi}
\begin{align}
\varphi_{0} & = \left( \frac{\M}{4\rBL} 
    + \frac{{\M}^2}{4\rBL^2} 
    + \frac{{\M}^3}{3\rBL^3} \right)
\,,\\
\varphi_{1} & = \left(\frac{\M}{16\rBL} 
    + \frac{{\M}^2}{16\rBL^2} 
    + \frac{{\M}^3}{20\rBL^3} 
    + \frac{{\M}^4}{40\rBL^4}\right)
\,,\\
\varphi_{2} & = \left( \frac{7{\M}^3}{20\rBL^3} 
    + \frac{21{\M}^4}{20\rBL^4} 
    + \frac{12{\M}^5}{5\rBL^5} \right)
\,.
\end{align}
\end{subequations}
The approximate solution makes the dependence of the Gauss--Bonnet hair~\footnote{The scalar field in \sGB gravity is hair of the second kind with its scalar charge determined by the \bh{} mass and spin~\cite{Kanti:1995vq}.}
on the dimensionless coupling constant $\aGBh$ and the dimensionless \bh{} spin $\chi$ explicit.
In particular, Eq.~\eqref{eq:sGB_hair_solution}
implies that the hair is composed of even-$l$, $m=0$ modes which follows from the symmetries of the Gauss--Bonnet invariant in Eq.~\eqref{eq:GBinvBLcoords}.
The leading-order term 
is the monopole $\Phi_{00}$, and it is already present for nonrotating \bh{}s; see Eq.~\eqref{eq:sGB_hair_Phi00}.
Its spin correction is negative, so we anticipate that the amplitude of the monopole is smaller around highly rotating \bh{}s.
The quadrupole $\Phi_{20}$, given in Eq.~\eqref{eq:sGB_hair_Phi20}, contributes at order $\chi^2$ and thus is a spin-induced, axisymmetric 
correction to the Gauss--Bonnet hair.

We use the approximate solution
in Eq.~\eqref{eq:sGB_hair_solution} to analyze and interpret the even-$l$, $m=0$ multipoles 
of the nonminimally coupled, massive scalar field in our simulations.

\subsubsection{Quasibound states of the massive scalar field}
\label{sec:qbs_theory}
Next, we summarize the key features of a minimally coupled, massive scalar field on a Kerr \bh{} background.
Its dynamics are governed by long-lived \QBS{s}~\cite{Detweiler:1980uk,Dolan:2007mj}.
In the small-mass approximation, $\M\mu\ll1$, the field's complex frequency, 
$\omega=\omega_{\rm{R}}+i\omega_{\rm{I}}$,
is~\cite{Detweiler:1980uk,Brito:2015oca},
\begin{align}
\label{eq:QBSfrequency}
\omega & \approx \mu \left( 1 - \frac{(\M\mu)^2}{2(l+n+1)^2} \right)
\\ & \quad 
    + i \nu_{lm} \frac{m\chi - 2\mu \rBLp}{\M}  (\M\mu)^{4l+5}
\,,\nonumber
\end{align}
with $\nu_{lm}$ given, e.g., in Eq.~(5) of Ref.~\cite{Ficarra:2018rfu},
and $n=0,1,2,\ldots$ denotes the overtone number. 

Note that the frequency spectrum is discrete, $\omega_{\rm{R}}\sim\mu$.
Therefore, it is sometimes likened to that of a hydrogen atom
with the scalar field condensate around the \bh{} being called a 
``gravitational atom.''
The frequency's imaginary part indicates a slow growth if a mode 
satisfies the superradiant condition $0<\omega_{\rm{R}}<m\Omega_{H}$, where $\Omega_{H}$ is the angular velocity of the horizon,
and a slow decay when a mode's frequency is outside the superradiant regime.

In the small-mass approximation, the scalar field solution is known in closed form and its radial profile is given in terms of Laguerre polynomials~\cite{Yoshino:2013ofa,Brito:2014wla}, 
\begin{align}
\Phi_{lm} &\propto \tilde{r}^{l} 
    \exp\left[-\frac{\tilde{r}}{2}\right]
    L^{2l+1}_{n} (\tilde{r})
\,,
\end{align}
where we introduce the short-hand
\begin{align}
\tilde{r} &= \frac{2 r \M \mu^{2}}{l+n+1}
\,.
\end{align}
The radial function of the fundamental mode, $n=0$, peaks around~\cite{Brito:2014wla,Benone:2014ssa}
\begin{align}
r_{\rm{peak}} &\approx \frac{l(l+1)}{(\M\mu)^2} \M
\,.
\end{align}
Outside the small-mass approximation, the spectra of a massive scalar field 
on Kerr \bh{}s have been computed numerically in Ref.~\cite{Dolan:2007mj}.

Complementary to the frequency-domain studies are evolutions in the time domain.
They range from single-mode evolutions demonstrating the field's growth due to the superradiant instability~\cite{Dolan:2012yt},
to general initial data yielding long-lived scalar ``wigs''~\cite{Witek:2012tr,Barranco:2013rua}.
The latter studies found beating patterns produced by the superposition of multiple modes 
(typically the fundamental and first overtone mode)
with closely spaced oscillation frequencies that yield a modulation of the signal.

The dominant \QBS{} mode of a massive scalar field is the $(l,m)=(1,1)$ multipole.
Therefore, we excite this mode in the scalar field initial data and monitor the evolution of the scalar's dipole,
$\Phi_{11}$, in our results.

\subsubsection{Late-time tails of the massive scalar field}
\label{sec:MassiveTails}
In addition to \QBS{s}, massive scalar perturbations can develop
oscillatory power-law tails at late times.
These tails are given by
\begin{align}
\label{eq:MassivePowerlawTail}
\Phi_{lm} & \propto t^{p}\sin(\mu t)
\,,
\end{align}
where the scalar mass sets the leading-order contribution to the oscillation frequency~\cite{Shlapentokh-Rothman:2023yav}.
At intermediate times, the tail is characterized by the exponent $p=-(l+3/2)$~\cite{Hod:1998ra}.
At late times, the fall-off becomes  $p=-5/6$~\cite{Koyama:2001ee,Shlapentokh-Rothman:2023yav}.
The latter is universal, i.e., it is independent of the field's multipole, its helicity, and of the \GR{} solution; it is found for 
the Schwarzschild, Reissner-Nordstr\"{o}m and Kerr 
spacetimes~\cite{Koyama:2001qw,Burko:2004jn,Konoplya:2006gq,Witek:2012tr,Zilhao:2015tya,Pasqualotto:2023yas}.

\subsection{Time evolution formulation}  
In this section, we present the
time evolution formulation of the 
equations of motion in
Eq.~\eqref{eq:4DeomsScalarRescaled}.

\subsubsection{Spacetime decomposition}
We employ the standard $3+1$ decomposition, in which the four-dimensional spacetime manifold is foliated into spatial hypersurfaces $\Sigma_t$ labeled by the coordinate time $t$.
Each hypersurface $\Sigma_t$ is determined by the induced metric 
$\gamma_{ab}=g_{ab}+n_an_b$, where $n^{a}$ is the timelike unit vector normal to the hypersurface and satisfies $n_an^a=-1$. 
From the induced metric we define the projection operator
\begin{align}
\gamma^{a}{}_{b} & = \delta^{a}{}_{b} + n^{a} n^{b}
\,,
\end{align}
which satisfies $\gamma^a{}_b n^b=0$;
the latter condition implies that the induced metric is spatial.

We express the spacetime line element in terms of the induced metric,
lapse function $\alpha$ and shift vector $\beta^{i}$
as,
\begin{align}
\label{eq:LineElement3p1}
\dif s^{2} & = g_{ab} \dif x^{a} \dif x^{b}
\\ & = 
    -(\alpha^2 - \beta^k \beta_k) \, \dif t^2 
    + 2\gamma_{ij} \beta^i \, \dif t \, \dif x^j 
    + \gamma_{ij} \, \dif x^i \, \dif x^j
\,.\nonumber 
\end{align}
We denote the covariant derivative and Ricci tensor associated with the induced metric by $D_i$ and $^{(3)}R_{ij}$.

To describe how the three-dimensional spatial slice $\Sigma_t$ is embedded in the four-dimensional manifold, we define the extrinsic curvature
\begin{align}
\label{eq:DefKij}
K_{ab} & = -\gamma^{c}{}_{a} \gamma^{d}{}_{b} \nabla_c n_d 
    = -\frac{1}{2} \Lie_{n}\gamma_{ab}
\,,
\end{align}
where $\Lie_n$ is the Lie derivative along the normal vector $n^a$.
The extrinsic curvature is symmetric and spatial, i.e., $K_{ab} n^{a} = 0$, and we denote it as $K_{ij}$ from now on.
Furthermore, we decompose the extrinsic curvature into its trace $K$ and tracefree parts $A_{ij}$ such that 
\begin{equation}
K_{ij}  = A_{ij} +\frac{1}{3}\gamma_{ij}K
\,.
\end{equation}
To express the Gauss--Bonnet invariant in terms of the $3+1$ variables, we introduce the gravito-electric and gravito-magnetic parts of the Weyl tensor
\begin{subequations}
\begin{align}
    E_{ij}&=\gamma^{a}{}_{i} \gamma^{b}{}_{j} n^c n^d W_{acbd} 
\\
    B_{ij}&=\gamma^{a}{}_{i} \gamma^{b}{}_{j} n^c n^d \,^{\ast}W_{acbd}
\,,
\end{align}
\end{subequations}
and rewrite Eq.~\eqref{eq:GBInvariant_vacuum_Weyl} as
\begin{equation}
    \RGB = 8 \left( E_{ij}E^{ij} - B_{ij}B^{ij} \right)
\,.
\end{equation}
In the decoupling limit, and assuming vacuum, the gravito-electric and gravito-magnetic tensors are given by
\begin{subequations}
\label{eq:EijBijInGR}
\begin{align}
\label{eq:EijInGR}
    E_{ij} = & ^{(3)}R^{\rm tf}_{ij} + \frac{1}{3} A_{ij} K - A_{i}{}^{k}A_{jk} + \frac{1}{3}\gamma_{ij} A_{kl}A^{kl}
\,,\\
\label{eq:BijInGR}
    B_{ij} = & -\epsilon_{(i|}{}^{kl}D_{l}A_{|i)k} 
\,,
\end{align}
\end{subequations}
where $^{(3)}R^{\rm tf}_{ij}$ is the trace-free part of the spatial Ricci tensor and $\epsilon_{ijk}$ is the  Levi-Civita tensor.

\subsubsection{Scalar field evolution equations}
\label{ssec:ScalarEvol}
To express the scalar field's equation of motion in Eq.~\eqref{eq:4DeomsScalarRescaled}
as a time evolution problem,
we introduce the conjugated momentum of the scalar field,
\begin{equation}
\label{eq:KPhi}
    K_{\Phi} = -\mathcal{L}_n \Phi
\,.
\end{equation}
Using this definition and Eq.~\eqref{eq:4DeomsScalarRescaled}, 
we find the evolution equations of the field and its conjugated momentum,
\begin{subequations}
\label{eq:TimeEvolSetScalar}    
\begin{align}
\label{eq:EvolPhi}
\dif_t \Phi = & -\alpha K_{\Phi}
\,,\\
\label{eq:EvolKPhi}
\dif_t K_{\Phi} = & - D^i \Phi D_i \alpha 
\\ & 
    -\alpha \left( D^i D_i \Phi - K K_{\Phi} \frac{\aGBh {\M}^2}{4} \RGB - \mu^2 \Phi \right) 
\,,\nonumber
\end{align}
\end{subequations}
where $\dif_{t} = \p_{t}-\Lie_{\beta}$ and $\Lie_{\beta}$ is the Lie derivative with respect to the shift vector.
During the numerical evolution, employ the \BSSN{} variables~\cite{Shibata:1995we,Baumgarte:1998te},
\begin{subequations}
\label{eq:BSSNvars}
\begin{align}
W &= \gamma^{-1/6},
&
\tgam_{ij} &= W^2\gamma_{ij}
\,,\\
K &= \gamma^{ij}K_{ij},
&
\tA_{ij} &= W^2\left(K_{ij}-\frac{1}{3}\gamma_{ij}K\right)
\,,\\
\tGam^i &= \tgam^{jk}\tGam^i{}_{jk}
\,.
\end{align}
\end{subequations}
Here, $W$ is the conformal factor, 
$\gamma=\det(\gamma_{ij})$,
$\tgam_{ij}$ is the conformal metric, 
$\tA_{ij}$ is the conformal trace-free extrinsic curvature,
$\tGam^i$ denotes the conformal connection function, and $\tilde{\Gamma}^{i}_{jk}$ is the Christoffel symbol of the conformal metric.

Our implementation follows the \sGB{} framework of Ref.~\cite{Witek:2018dmd}.
In terms of the \BSSN{} variables, the scalar evolution equations become
\begin{subequations}
\label{eq:ScalarEvolBSSN}
\begin{align}
\dif_t\Phi ={}& -\alpha K_{\Phi}
\,,\\
\dif_t K_{\Phi} ={}&
-W^2\tD^i\alpha\,\tD_i\Phi
\nonumber\\
&-\alpha\left[
W^2\tD^i\tD_i\Phi
-W\tD^i W\,\tD_i\Phi
-KK_{\Phi} 
\right.\\ & \left.\qquad
+\frac{\aGBh {\M}^2}{4}\RGB
-\mu^2\Phi
\right]
\,,\nonumber 
\end{align}
\end{subequations}
where indices on conformal quantities are raised with $\tgam^{ij}$ and
$\tD_i$ is the covariant derivative compatible with $\tgam_{ij}$.

\subsubsection{Scalar field initial data}
\label{ssec:ScalarInitData}
Next, we specify the fields' initial data.
For simplicity, we consider scalar fields that are momentarily at rest at the beginning of a simulation,
i.e., we set
\begin{equation}
\label{eq:initialKPhi}
K_{\Phi}(t=0) = 0
\,.
\end{equation}
Since the Kerr background and the Gauss--Bonnet source are axisymmetric, they source only axisymmetric ($m=0$) scalar modes.
The \QBS{s} due to the massive potential are dominated by the $l=m=1$ mode.
Therefore, we initialize the scalar field as a dipolar Gaussian shell,
\begin{align}
\label{eq:initial-Gaussian11}
\Phi(t=0) & = A \exp\left[-\frac{(r-r_0)^2}{\sigma^2}\right]\Sigma_{11}(\theta, \phi)
\,,
\end{align}
in the majority of our simulations.
Here, 
\begin{align}
\Sigma_{11}(\theta,\phi) & = Y_{1-1}-Y_{11}
=\sqrt{3/(2\pi)}\sin\theta\cos\phi
\,,    
\end{align}
denotes the real $l=1$, $m=\pm1$ combination of spherical harmonics
$Y_{lm}(\theta,\phi)$,
and $(A,r_0,\sigma)$ are the amplitude, peak location, and width of the Gaussian.

In addition, we also perform few simulations with an initially vanishing field,
\begin{equation}
\label{eq:initial-Phi=0}
    \Phi(t=0) = 0,
\end{equation}
to investigate how the field's dynamics depend on the choice of initial data.

\section{Numerical setup}
\label{sec:numerical setup} 
In this section, we describe the numerical framework and simulation setup.
We first summarize the computational infrastructure and numerical methods, and then present the initial data, parameter choices, extraction procedure, and set of simulations analyzed in this work.

\subsection{Code description}
We perform the evolutions with the
\ETK{}~\cite{steven_r_brandt_2026_21298233, Loffler:2011ay, Zilhao:2013hia}
and an updated version of the
\CanudasGB{} thorns~\cite{CanudaEdGB_repo}
of the \Canuda{} code~\cite{witek_helvi_2023_7791842}. 
We start with the existing \sGB{} implementation of Ref.~\cite{Witek:2018dmd}, which evolves a scalar field sourced by the Gauss--Bonnet invariant 
in the decoupling approximation.
We extend this code by adding the scalar mass term to the equations of motion.
In all simulations, the background is initialized as a Kerr \bh{} in quasi-isotropic coordinates and then held fixed, while the scalar field is evolved.

The scalar field is initialized and evolved through the \CanudasGB{} thorns~\cite{CanudaEdGB_repo}.
They consist of
\texttt{EdGB\_dec\_Base} which stores the evolved variables and model choices, \texttt{EdGB\_dec\_Init} which sets the scalar initial data, and \texttt{EdGB\_dec\_Evol} which evolves the scalar field. 
The fixed Kerr background is provided by \texttt{KerrQuasiIsotropic}, while the metric, lapse, and shift are registered through \texttt{ADMBase} and kept fixed in time during the evolution. 
During the evolution we employ the method of lines.
The time integration of the scalar field is carried out with the \texttt{MoL} thorn using a fourth-order Runge--Kutta integrator.
Spatial derivatives
are computed with fourth-order finite difference stencils.
Mesh refinement and domain decomposition are handled by 
\Carpet{}~\cite{Schnetter:2003rb}. 

We use the \texttt{Multipole} thorn to extract scalar field multipoles, $\Phi_{lm}$, on coordinate spheres of fixed extraction radii $\rex$. 
We decompose the field by projecting it onto spherical harmonics, $Y_{lm}$,
\begin{equation}
\label{eq:PhiWaveforms}
\Phi_{lm}(t,\rex)
=
\int d\Omega\,
\Phi(t,\rex,\theta,\varphi)
Y_{lm}^{*}(\theta,\varphi),
\end{equation}
where
$d\Omega=\sin\theta\,d\theta\,d\varphi$
and the asterisk denotes complex conjugation.

\subsection{Simulation setup}
We perform the simulations on three-dimensional Cartesian grids.
The grid consists of seven refinement levels centered around the \bh{} with boundaries at 
$r/\M=\{256,128,32,6,3,1.5,0.75\}$;
the outer boundary is located at
$x,y,z=\pm256\M$.
The grid spacing decreases from $\Delta x=1\M$ on the outermost level to 
$\Delta x=1\M/2^{6}=\M/64$ on the innermost level.
We set the Courant factor to $0.25$.
The simulations are carried out in 
geometric units, i.e.,
lengths and times are measured in units of the \bh{} mass $\M$
which we set to $\M=1$ in code units.

The background spacetime is set to the Kerr metric in quasi-isotropic coordinates,
given by Eqs.~\eqref{eq:KerrBLMetricFunctions} and~\eqref{eq:BLvsKQIRadialCoordinate},
and kept fixed throughout a simulation.
We vary the dimensionless spin in the range $a/{\M}\in\{0,\ldots,0.99\}$.

In most of our simulations the scalar field is initialized as a localized Gaussian perturbation 
with $A=1$, $r_0=6\M$ and $\sigma=\M$,
and
proportional to the dipole $Y_{11}$;
see Eq.~\eqref{eq:initial-Gaussian11}.
We also perform a small number of runs with vanishing initial scalar field as a check, but these runs are not part of the main parameter survey.
Across the survey, we vary the scalar mass $\M\mu$ and the \bh{} spin $a/\M$ while keeping the same initial data and numerical infrastructure. The set of simulations used in this work is summarized in Table~\ref{tab:simulations_table}.

During the evolution, spherical harmonic modes of the field $\Phi_{lm}$ (see Eq.~\eqref{eq:PhiWaveforms}) are extracted at $\rex=20\M$.
In the analysis below, we focus mainly on $\Phi_{00}$, $\Phi_{20}$, and $\Phi_{11}$.
The even-$l$, $m=0$ modes track the scalar hair sourced directly by the Gauss--Bonnet invariant, while $\Phi_{11}$ follows the massive scalar's response introduced by the initial Gaussian perturbation.

\begin{table}[b!]
\caption{\label{tab:simulations_table}
Overview of simulations.
We vary the scalar's mass parameter $\M\mu$, the \bh{} spin $a/\M$
and indicate if the field is coupled to 
curvature
($\hat{\alpha}_{\rm{GB}} = 1$)
or not ($\hat{\alpha}_{\rm{GB}} = 0$).
}
\begin{ruledtabular}
\begin{tabular}{c c c c}
    Run &
    ${\M}\mu$ &
    $a/{\M}$ &
    $\hat{\alpha}_{\rm{GB}}$ \\
    \hline
    \stepcounter{run}\arabic{run} & $0.0$  & $0.0$ & $1$ \\
    \stepcounter{run}\arabic{run} & $0.1$  & $0.0$ & $1$ \\
    \stepcounter{run}\arabic{run} & $0.42$ & $0.0$ & $1$ \\
    \stepcounter{run}\arabic{run} & $1.0$  & $0.0$ & $1$ \\
    \hline
    \stepcounter{run}\arabic{run} & $0.0$  & $0.3$ & $1$ \\
    \stepcounter{run}\arabic{run} & $0.1$  & $0.3$ & $1$ \\
    \stepcounter{run}\arabic{run} & $0.42$ & $0.3$ & $1$ \\
    \stepcounter{run}\arabic{run} & $1.0$  & $0.3$ & $1$ \\
    \hline
    \stepcounter{run}\arabic{run} & $0.0$   & $0.7$ & $1$ \\
    \stepcounter{run}\arabic{run} & $0.1$   & $0.7$ & $1$ \\
    \stepcounter{run}\arabic{run} & $0.187$ & $0.7$ & $1$ \\
    \stepcounter{run}\arabic{run} & $0.42$  & $0.7$ & $1$ \\
    \stepcounter{run}\arabic{run} & $0.6$   & $0.7$ & $1$ \\
    \stepcounter{run}\arabic{run} & $0.8$   & $0.7$ & $1$ \\
    \stepcounter{run}\arabic{run} & $1.0$   & $0.7$ & $1$ \\
    \hline
    \stepcounter{run}\arabic{run} & $0.0$  & $0.99$ & $1$ \\
    \stepcounter{run}\arabic{run} & $0.1$  & $0.99$ & $1$ \\
    \stepcounter{run}\arabic{run} & $0.42$ & $0.99$ & $1$ \\
    \stepcounter{run}\arabic{run} & $0.42$ & $0.99$ & $0$    \\
    \stepcounter{run}\arabic{run} & $1.0$  & $0.99$ & $1$ 
    \end{tabular}
\end{ruledtabular}
\end{table}

To assess the numerical error we perform a convergence analysis.
We repeat simulation No. $18$ in Table~\ref{tab:simulations_table},
with $a/\M=0.99$ and $\M\mu=0.42$, 
with resolutions
$\Delta x_m=0.9143\M$ and $\Delta x_h=0.8\M$,
while the lowest resolution is the default of $\Delta x_l=1.0\M$.
We find third-order convergence in the scalar multipoles.
We compute the relative error between the low and high resolution solutions,
\begin{equation}
    \epsilon_{\rm rel}(t)
    =
    \frac{\left|\Phi_{lm}^{\rm l
    }(t)-\Phi_{lm}^{\rm h}(t)\right|}
    {\left|\Phi_{lm}^{\rm h}(t)\right|}
\,,
\end{equation}
averaged over the retarded time interval
$0\leq(t-r_{\rm ex}) /\M\leq500$.
For the $\Phi_{00}$ and $\Phi_{11}$ modes extracted at
$r_{\rm ex}=20\M$, we find
$\epsilon_{\rm rel}\simeq 1.2\%$ and $ \lesssim 0.3\%$,
respectively.

\section{Results}
\label{sec:results}
In this section, we present simulations of a massive scalar field in \sGB gravity evolving on a rotating \bh{} background with the computational setup 
described in Sec.~\ref{sec:numerical setup}. 
With our simulations we aim to address two main questions:
1) Is the growth of the \sGB{} hair affected by the scalar's massive potential and, if so, how is it modified?
2) How are the \QBS{s} of the massive scalar field changed by its nonminimal coupling to gravity?
Besides these effects, we also investigate their dependence on the \bh{} spin.

\begin{figure}[t]
    \centering
    \begin{tikzpicture}

        \node[anchor=south west, inner sep=0] (full)
            at (0,5.7cm)
            {\includegraphics[width=\columnwidth]
            {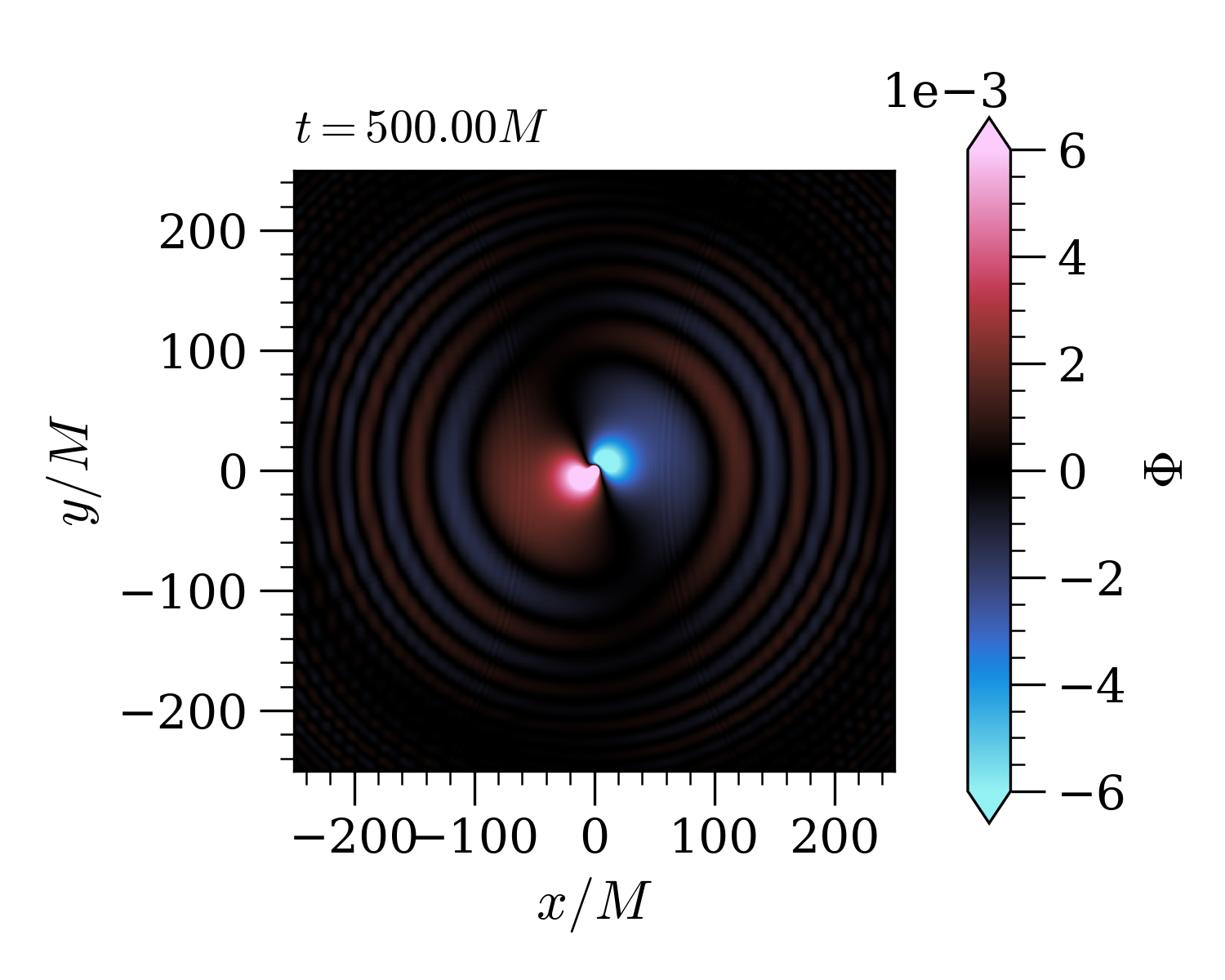}};
        \node[anchor=south west, inner sep=0] (zoom)
            at (0,0)
            {\includegraphics[
            width=\columnwidth,
            trim=0 0 0 0.5cm,
            clip]{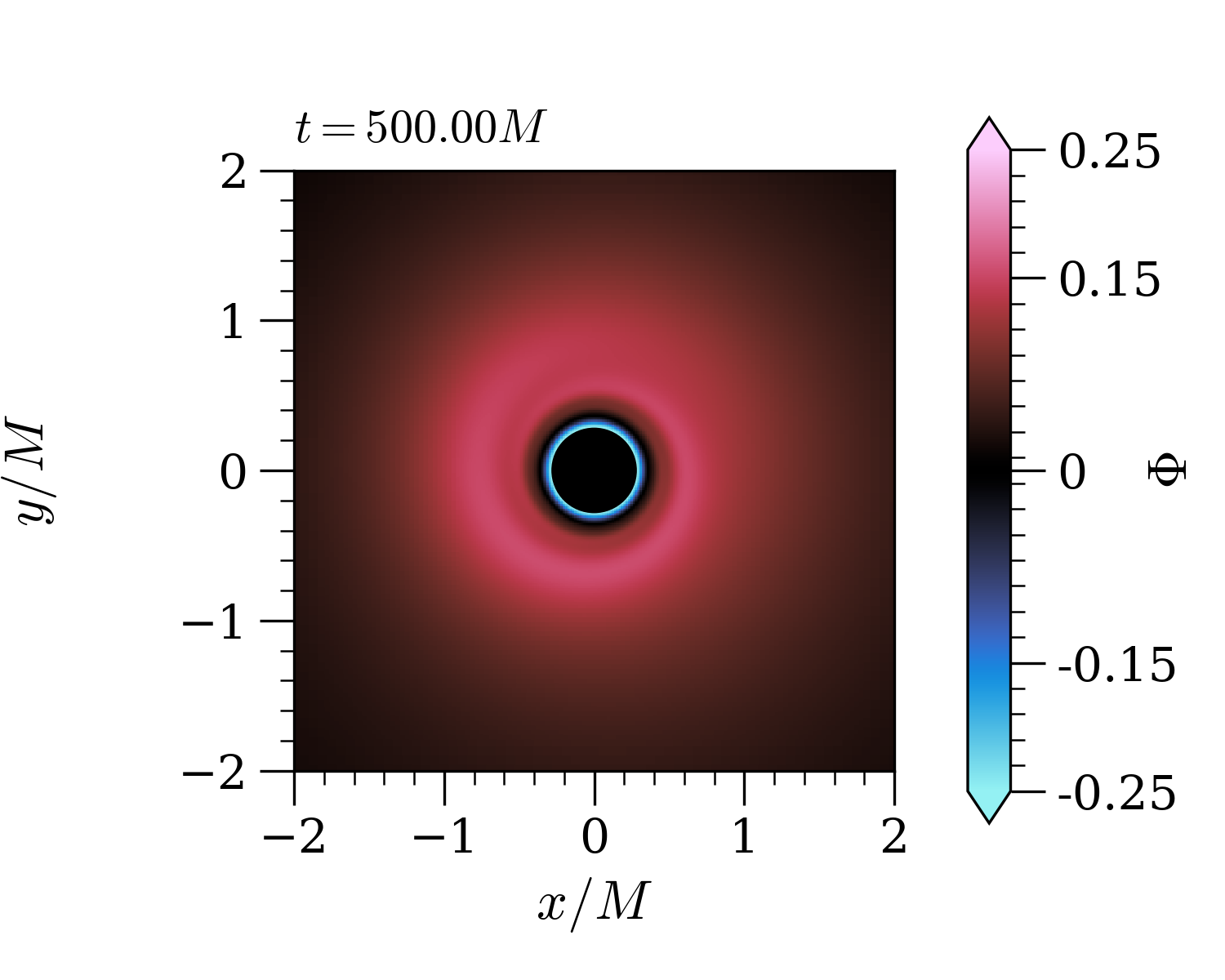}};
        
        \coordinate (c) at
            ($(full.south west)!0.49!(full.south east)
            +(0,3.60cm)$);

        \draw[magenta, thick]
            ($(c)+(-0.15cm,-0.15cm)$)
            rectangle
            ($(c)+(0.15cm,0.15cm)$);

        \coordinate (zoomTL) at
            ($(zoom.north west)+(0.25*\columnwidth,-0.90cm)$);

        \coordinate (zoomTR) at
            ($(zoom.north west)+(0.73*\columnwidth,-0.90cm)$);

        \draw[magenta, thick, dashed]
            ($(c)+(-0.10cm,-0.10cm)$) -- (zoomTL);

        \draw[magenta, thick, dashed]
            ($(c)+(0.10cm,-0.10cm)$) -- (zoomTR);

    \end{tikzpicture}
    \caption{Two-dimensional snapshots of the scalar field $\Phi$ with mass parameter $\M\mu=0.42$, evolving on a \bh{} of spin $a/\M=0.99$ at $t=500\M$,
    in the equatorial $xy$ plane.
    Top: display of the full domain.
    Bottom: zoom-in of the central region.
    The black disk marks the event horizon at the quasi-isotropic coordinate radius
    $r_{+} \simeq 0.285\,\M$.}
    \label{fig:xy_zoom_compare}
\end{figure}

\begin{figure}[t]
    \centering
    \begin{tikzpicture}

        \node[anchor=south west, inner sep=0] (full)
            at (0,5.7cm)
            {\includegraphics[width=\columnwidth]
            {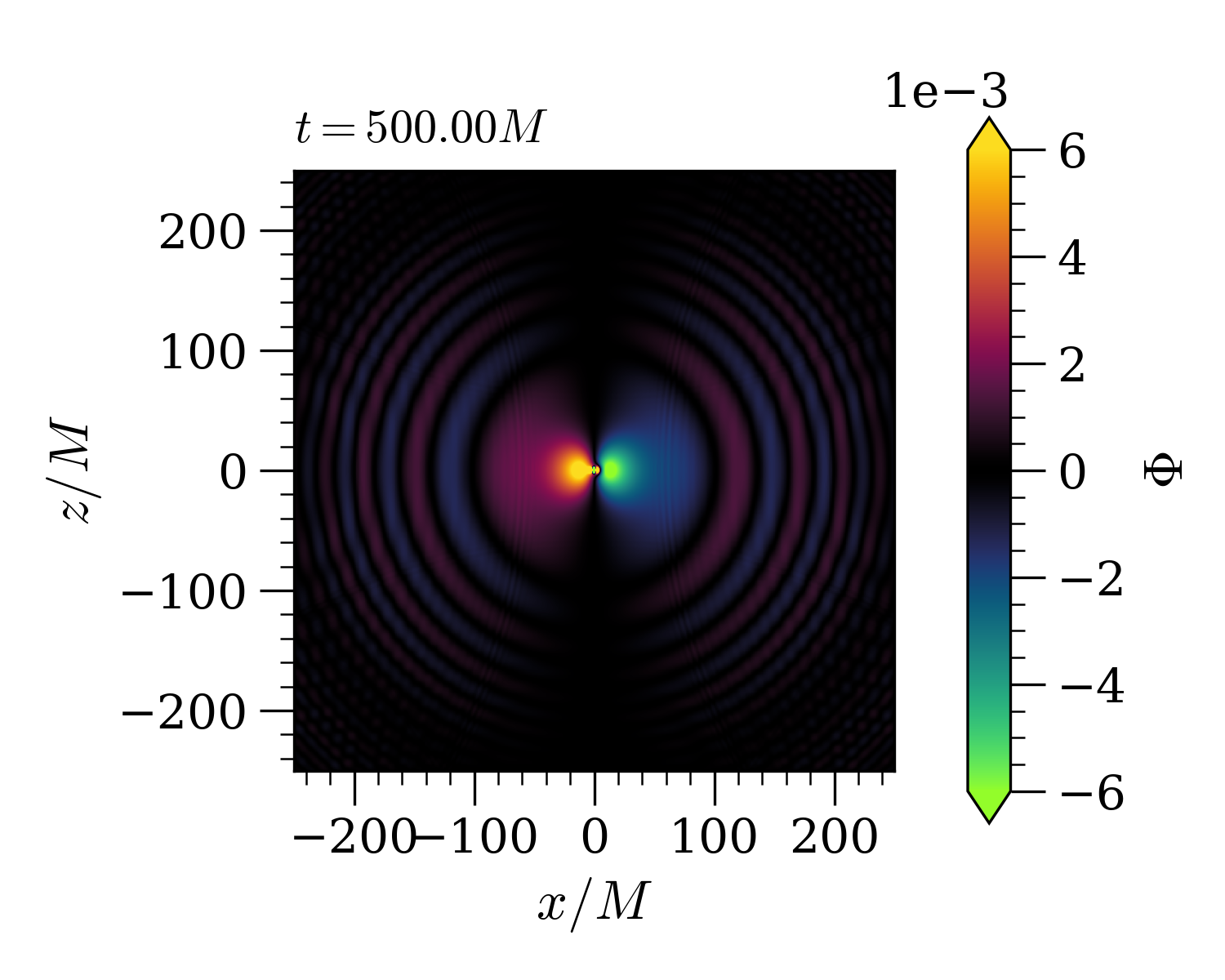}};
        \node[anchor=south west, inner sep=0] (zoom)
            at (0,0)
            {\includegraphics[
            width=\columnwidth,
            trim=0 0 0 0.5cm,
            clip]{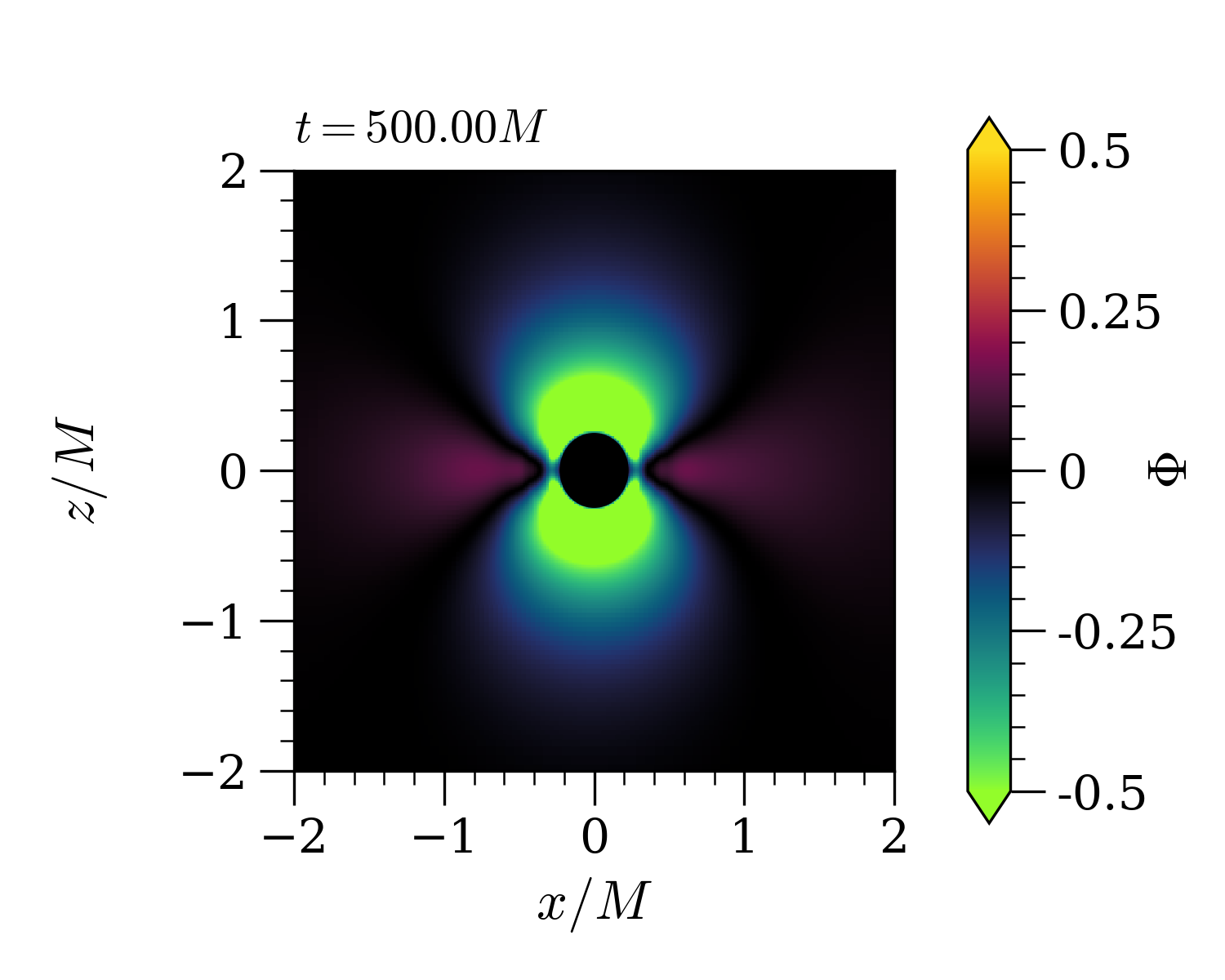}};
        
        \coordinate (c) at
            ($(full.south west)!0.49!(full.south east)
            +(0,3.60cm)$);

        \draw[LimeGreen!20!BlueGreen, thick]
            ($(c)+(-0.15cm,-0.15cm)$)
            rectangle
            ($(c)+(0.15cm,0.15cm)$);

        \coordinate (zoomTL) at
            ($(zoom.north west)+(0.24*\columnwidth,-0.90cm)$);

        \coordinate (zoomTR) at
            ($(zoom.north west)+(0.73*\columnwidth,-0.90cm)$);

        \draw[LimeGreen!20!BlueGreen, thick, dashed]
            ($(c)+(-0.10cm,-0.10cm)$) -- (zoomTL);

        \draw[LimeGreen!20!BlueGreen, thick, dashed]
            ($(c)+(0.10cm,-0.10cm)$) -- (zoomTR);

    \end{tikzpicture}
    \caption{\label{fig:xz_zoom_compare}
    Same as Fig.~\ref{fig:xy_zoom_compare}, but for the meridional $xz$ plane.
    The central black disk marks the \bh{.}}
\end{figure}

To obtain a broad overview of the scalar's features and spatial structures, we  present two-dimensional snapshots of the field
in the equatorial ($xy$) and meridional ($xz$) planes in Figs.~\ref{fig:xy_zoom_compare} and~\ref{fig:xz_zoom_compare}, respectively,
at time $t=500\M$.
Exemplarily, we show the scalar field with mass parameter $\M\mu=0.42$ evolved on a rotating \bh{} background
with dimensionless spin $a/ \M=0.99$.
Animations presenting the scalar's growth and evolution are available on our Canuda Numerical Relativity YouTube channel~\cite{CanudaMassiveSGBVideos}. 

The top panels of Figs.~\ref{fig:xy_zoom_compare} and~\ref{fig:xz_zoom_compare} 
display the scalar field on the entire numerical domain.
We see that, far from the \bh{,}
the scalar does not simply decay as a massless field would.
Instead, it develops an extended, long-lived, oscillatory structure 
due to the mass term that partially traps the scalar field around the \bh{.}
We refer to this structure as scalar ``cloud'' or ``condensate.'' 
We see this behavior again in the long-lived oscillations of the multipoles below.

The bottom panels of Figs.~\ref{fig:xy_zoom_compare} and~\ref{fig:xz_zoom_compare} 
zoom in to the region very close to the \bh{,}
where the spacetime curvature is largest.
The central black region indicates the
event horizon located at $r_{+}\simeq 0.285\,\M$
in quasi-isotropic coordinates; see Eq.~\eqref{eq:BLvsKQIRadialCoordinate}. 
In the bottom panel of Fig.~\ref{fig:xy_zoom_compare}
we see that the scalar field is approximately symmetric in the equatorial plane and,
to leading order, it exhibits a monopole that is sourced by the Gauss--Bonnet invariant.
In the meridional plane shown in the bottom panel of Fig.~\ref{fig:xz_zoom_compare},
the scalar's amplitude is negative along the $x=0$ axis and the monopole is deformed by the $(l,m)=(2,0)$ mode due to the high \bh{} spin.
This structure close to the \bh{} is consistent with scalar hair in \sGB{} gravity and is well approximated by Eqs.~\eqref{eq:sGB_hair_solution}.

In summary, our simulations demonstrate two main features: the Gauss--Bonnet invariant sources the axisymmetric scalar hair, while the mass term supports long lived oscillations of nonaxisymmetric modes.

We organize the results according to these two effects. 
To start, we discuss how the evolution depends on the choice of scalar field initial data. 
We then fix the \bh{} spin and vary the scalar field mass parameter $\M\mu$ to study the effect of the mass term
on the \sGB hair.
Next, we compare simulations with and without the Gauss--Bonnet coupling.
Finally, we discuss the field's dependence on the \bh{} spin of the background spacetime.

In the following figures, 
we present position and time in units of the \bh{} mass $\M$.
In legends referring to the scalar mass parameter, we make the choice $\M=1$ explicit and state $\mu$ when referring to $\M\mu$.

\subsection{Evolution of different scalar field initial data}
We begin by comparing simulations with different types of initial data for the scalar field to assess their impact 
on the evolution.
In particular, we compare simulations in which the scalar is initialized
as zero, Eq.~\eqref{eq:initial-Phi=0},
or as a (dipolar) Gaussian shell
given by Eq.~\eqref{eq:initial-Gaussian11}.
Both simulations use identical scalar mass parameters ${\rm\M}\mu = 0.42$ and \bh{} spins $a/{\rm\M} = 0.7$.

\begin{figure}[h]
    \centering
    \includegraphics[width=0.48\textwidth]{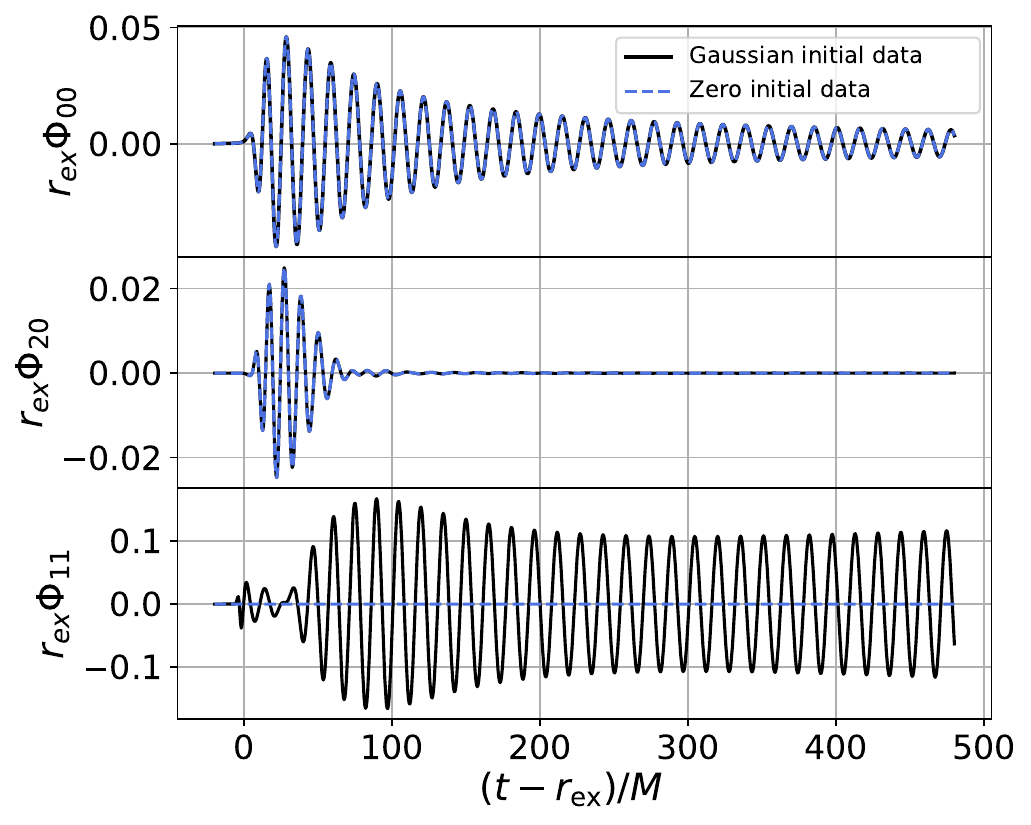}
    \caption{\label{fig:initial_data_comparison}
    Evolution of scalar field with mass parameter ${\rm\M}\mu = 0.42$ on a rotating \bh{} background with spin $a/{\rm\M}=0.7$.
    The field is initialized as a Gaussian (solid black) or zero (dashed blue).
    From top to bottom, we display the real part of the scalars' multipoles with $(l,m)=(0,0)$, $(2,0)$ and $(1,1)$
    shifted in time and rescaled by the extraction radius $\rex=20{\rm\M}$.}
\end{figure}

The results are shown in Fig.~\ref{fig:initial_data_comparison}, where we present the 
$(l,m)=(0,0)$ (top panel),
$(l,m)=(2,0)$ (middle panel),
and
$(l,m)=(1,1)$ (bottom panel)
multipoles extracted at $\rex=20 {\rm\M}$
for both types of initial data.

The evolution of the monopole $\Phi_{00}$ and quadrupole $\Phi_{20}$ in the top and middle panels of Fig.~\ref{fig:initial_data_comparison},
is identical for both simulations.
This indicates that these axisymmetric modes are insensitive to the specific initial configuration.
Instead, the axisymmetric Gauss--Bonnet source excites and drives the axisymmetric scalar modes.

In contrast, the dipole $\Phi_{11}$ is only excited when it is present in the initial perturbation
and remains absent otherwise;
see bottom panel of Fig.~\ref{fig:initial_data_comparison}.
Our results verify that 
the Gauss--Bonnet invariant, which is axisymmetric, indeed does not source the $l = m = 1$ \QBS{} mode.
It is only the Gaussian perturbation 
that excites the \QBS{} dynamics.
Therefore, we focus on evolutions with 
a Gaussian shell as initial data for the remainder of this work.

\subsection{Signatures of the mass term}
In this section, we investigate 
the signatures of the
mass term in the scalar field's evolution.
Therefore, we vary the dimensionless mass parameter in the range ${\rm\M}\mu\in \{0.0, 1.0\}$ while keeping the \bh{} spin fixed.
We first examine the spatial profile of the scalar field and then analyze the evolution of its dominant multipoles.

\begin{figure}[t]
\centering
\includegraphics[width=0.48\textwidth]{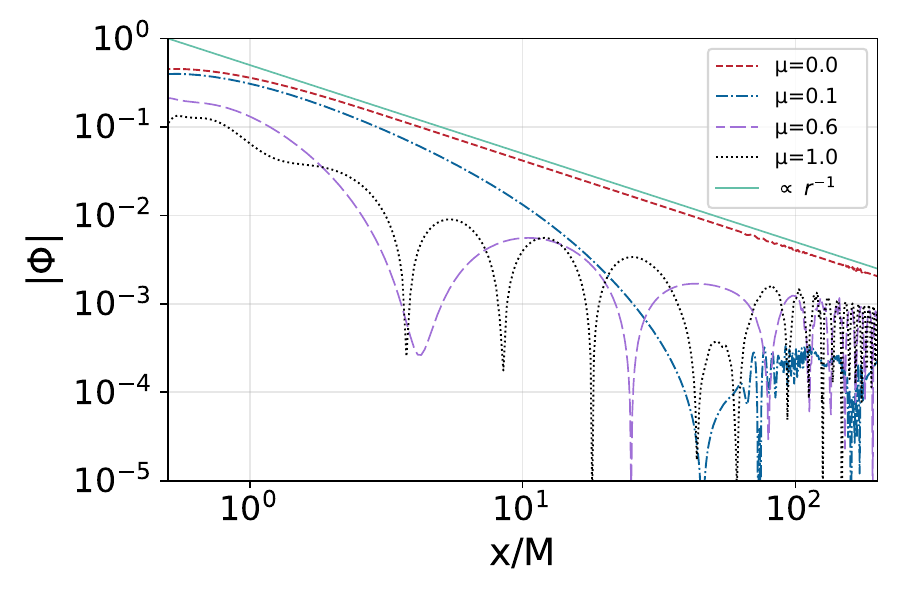}
\caption{\label{fig:profile_phi}
Profile of the scalar field along the $x$-axis at $t=450{\rm\M}$
around a \bh{} with spin $a/{\rm\M}=0.7$.
We display the profiles for fields with varied mass parameters
and include a curve $\propto r^{-1}$ (solid green) for the expected analytical fall-off of Gauss--Bonnet hair with $\mu = 0$.}
\end{figure}

Fig.~\ref{fig:profile_phi} displays the absolute value of the scalar field $|\Phi|$ along the $x$-axis
at $t=450{\rm\M}$
which is representative of the field's late-time, steady-state profile.
We set the \bh{} spin to $a/{\rm\M}=0.7$, and vary the 
mass parameter ${\rm\M}\mu=\{0.0,0.1,0.6,1.0\}$.
We add a line with the analytically expected fall-off $\propto r^{-1}$ (solid green) of a massless scalar field in \sGB{} gravity;
see Eqs.~\eqref{eq:sGB_hair_solution} and~\eqref{eq:IDDilatonHair_varphi}.

The profile of the massless field (dashed red) indeed follows this analytical fall-off $\propto r^{-1}$.
As the mass is switched on, the bulge of the scalar field 
(corresponding to the ``hair'')
is confined to the region close to the \bh{,}
and the field's amplitude is suppressed outside this region.
Furthermore, the mass induces spatial oscillations.

The transition from the stationary to the oscillating phase occurs closer to the \bh{} with increasing mass parameter.
Compare, for example, the profiles for ${\rm\M}\mu=0.1$ (dash-dotted blue) and ${\rm\M}\mu=1.0$ (dotted black) in Fig.~\ref{fig:profile_phi}: 
for ${\rm\M}\mu=0.1$, the field decays roughly as $1/r$ close to the \bh{} and begins to oscillate around $x \sim 80\M$ (dash-dotted blue) 
while for ${\rm\M}\mu=1.0$, we see oscillations beginning much closer to the \bh{} around $x \sim 0.8\M$ (dotted black).
Complementary to this result, we also find that the amplitude of the field is suppressed for increasing mass parameters. 
Focusing again on ${\rm\M}\mu=0.1$ (dash-dotted blue) and ${\rm\M}\mu=1.0$ (dotted black) in Fig.~\ref{fig:profile_phi}, we see that the magnitude of the field is smaller for ${\rm\M} \mu = 1.0$ compared to ${\rm\M} \mu = 0.1$.
To summarize, we find that the spatial profile of the field is impacted in the following ways as we increase the mass parameter: 
higher mass suppresses the amplitude more, 
it brings the transition to the oscillatory phase closer to the \bh{,} 
and induces higher-frequency radial oscillations.
These mass-dependent features are consistent with contributions from a massive \QBS{.} 

\begin{figure*}[h]
    \centering
    \includegraphics[width=0.325\textwidth]{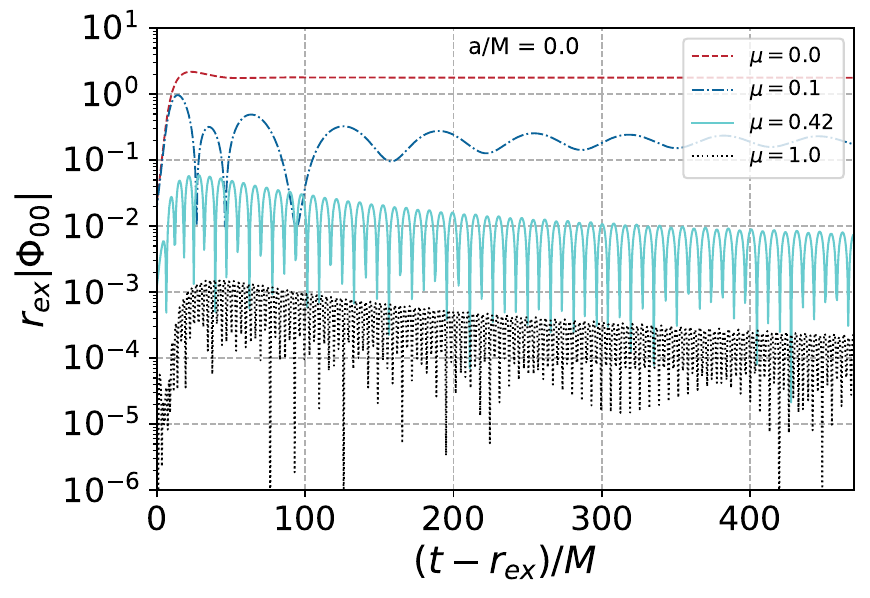}
    \includegraphics[width=0.325\textwidth]{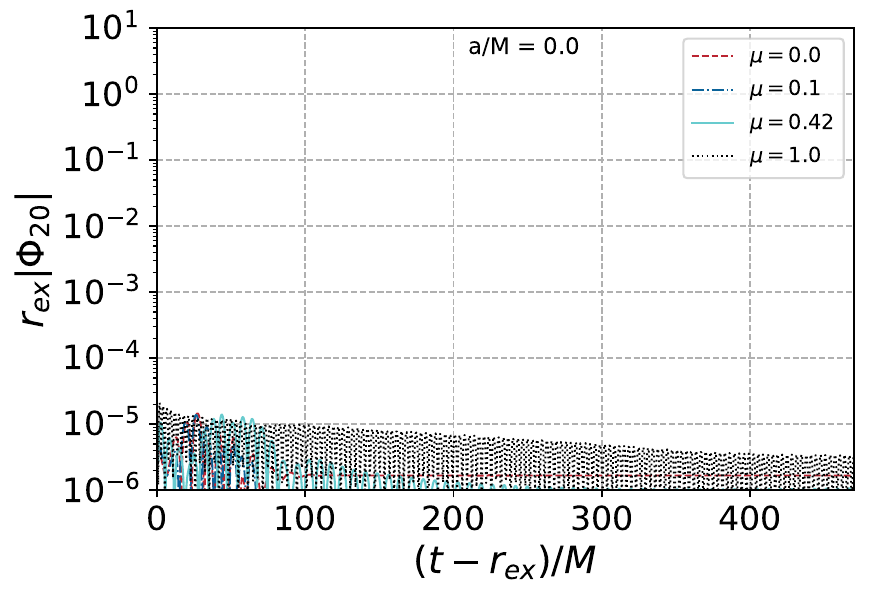}
    \includegraphics[width=0.325\textwidth]{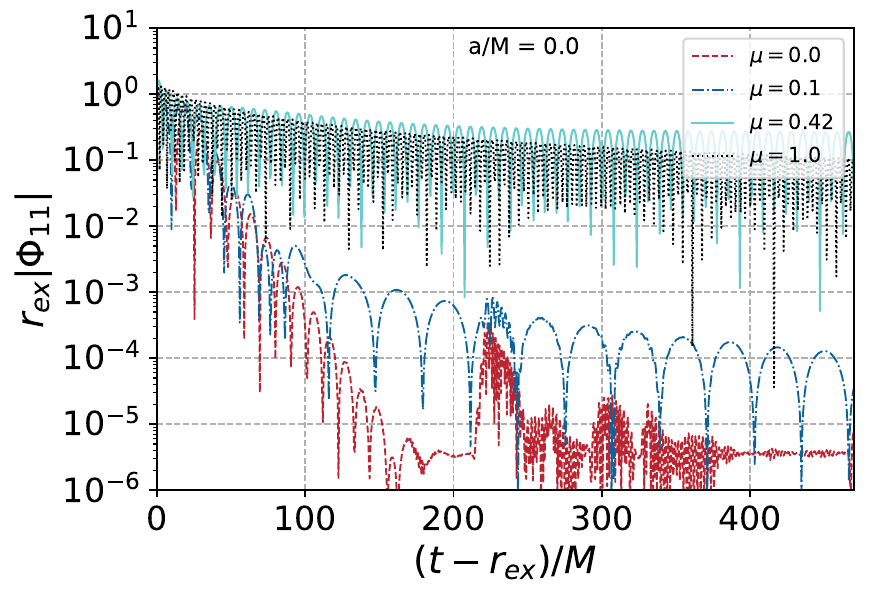}
    \caption{\label{fig:fixed spin 0.0}
    Time evolution of the scalar field around a nonrotating \bh{} 
    ($a/{\rm\M} = 0.0$) for different values of the mass parameter ${\rm\M}\mu$
    (with ${\rm\M}=1$ in code units).
    We display the real parts of the $(l,m)=(0,0)$ mode (left panel), the $(l,m)=(2,0)$ mode (middle panel) and the $(l,m)=(1,1)$ mode (right panel),
    shifted in time and rescaled by the extraction radius $\rex=20$M.}
\end{figure*}

\begin{figure*}[h]
    \centering
    \includegraphics[width=0.325\textwidth]{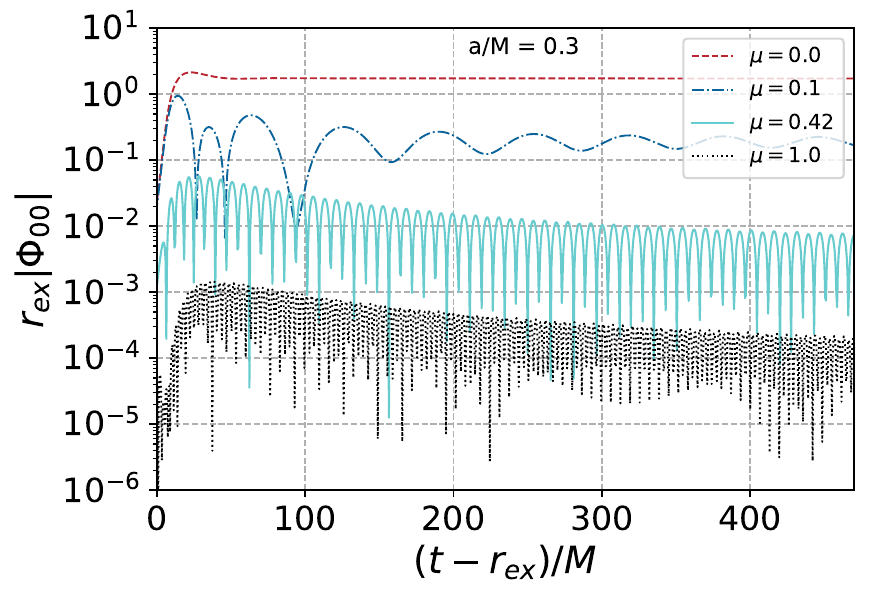}
    \includegraphics[width=0.325\textwidth]{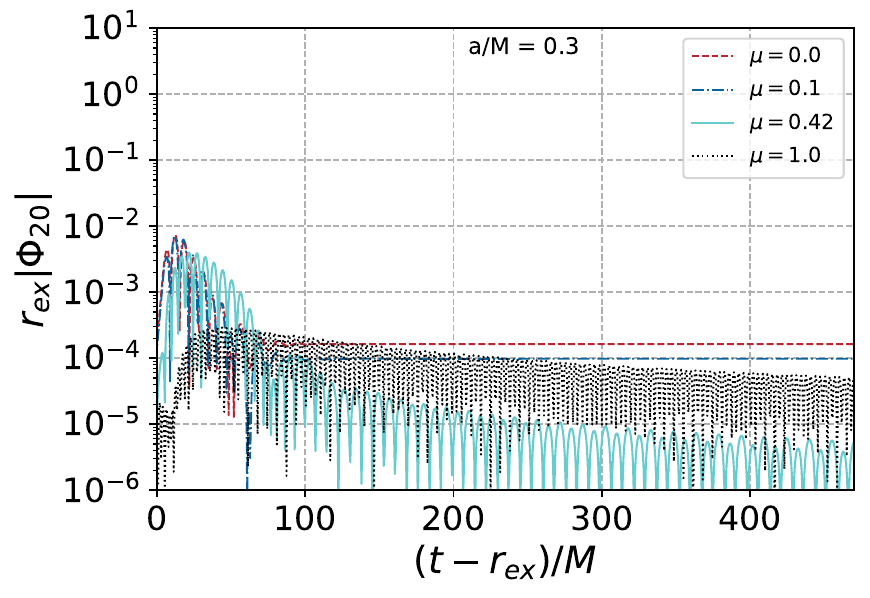}
    \includegraphics[width=0.325\textwidth]{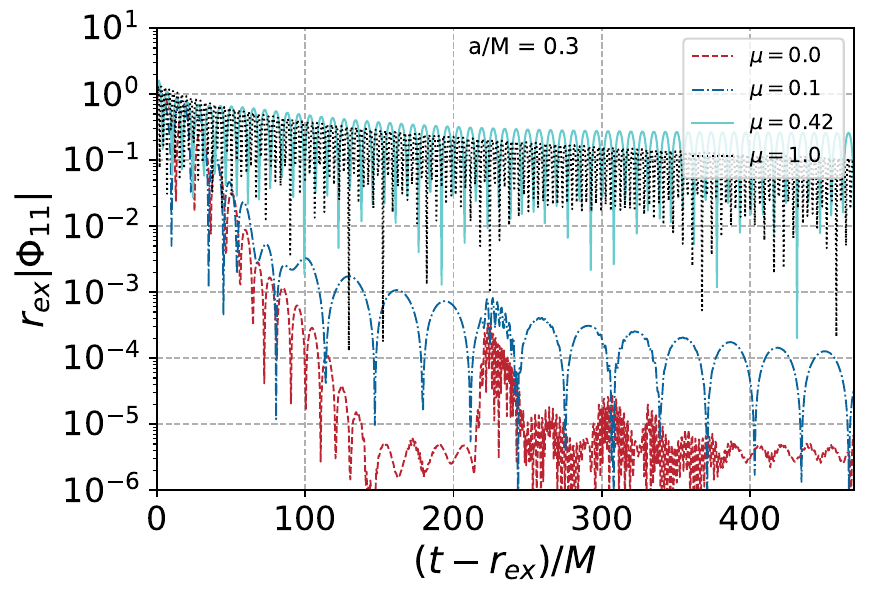}
    \caption{\label{fig:fixed spin 0.3}
    Same as Fig.~\ref{fig:fixed spin 0.0} but for a \bh{} with spin $a/{\rm\M} = 0.3$.}
\end{figure*}

\begin{figure*}[h]
    \centering
    \includegraphics[width=0.325\textwidth]{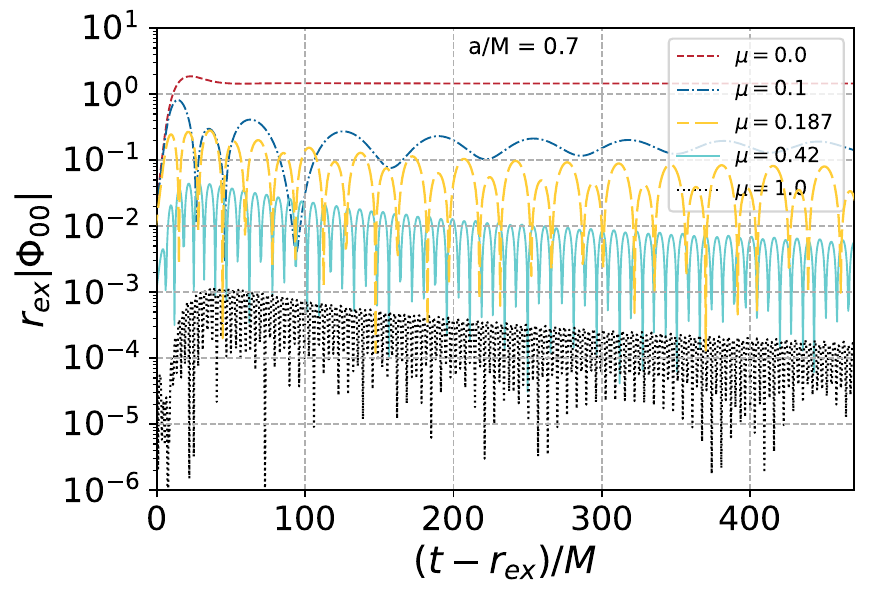}
    \includegraphics[width=0.325\textwidth]{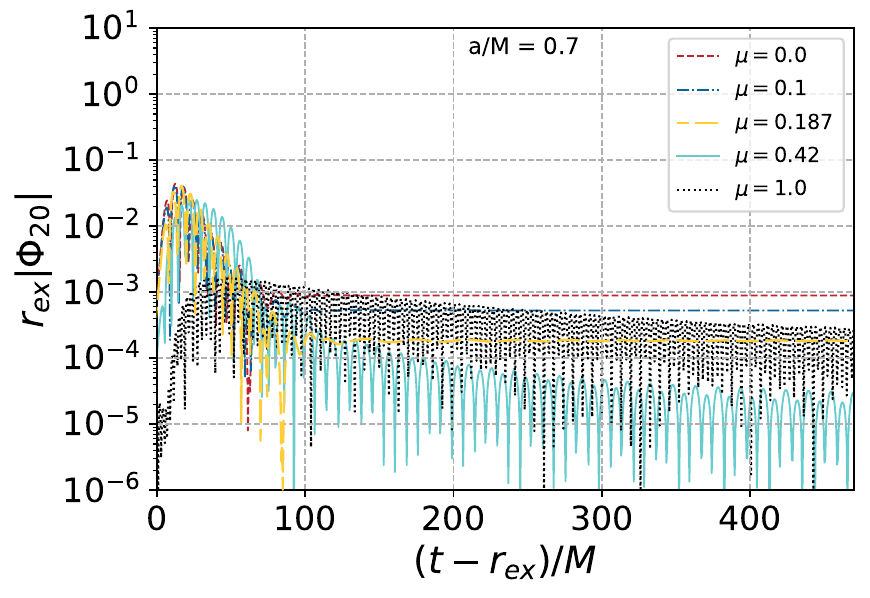}
    \includegraphics[width=0.325\textwidth]{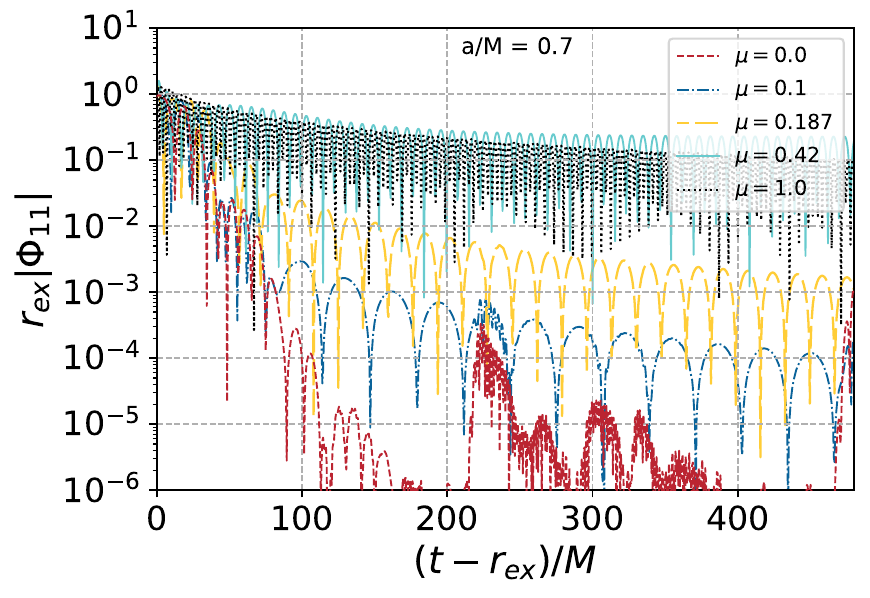}
\caption{\label{fig:fixed spin 0.7}
Same as Fig.~\ref{fig:fixed spin 0.0} but for a \bh{} with spin $a/{\rm\M} = 0.7$.}
\end{figure*}

\begin{figure*}[h]
    \centering
    \includegraphics[width=0.325\textwidth]{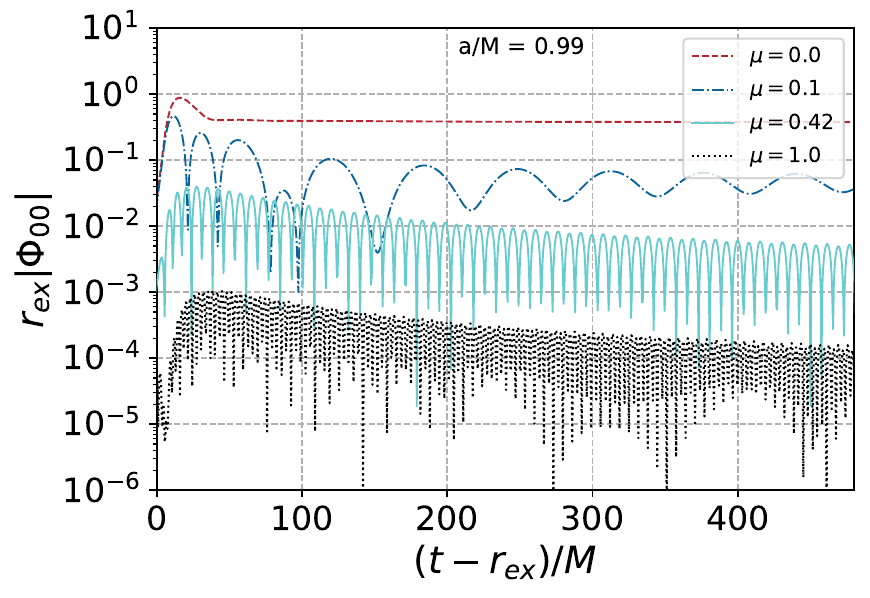}
    \includegraphics[width=0.325\textwidth]{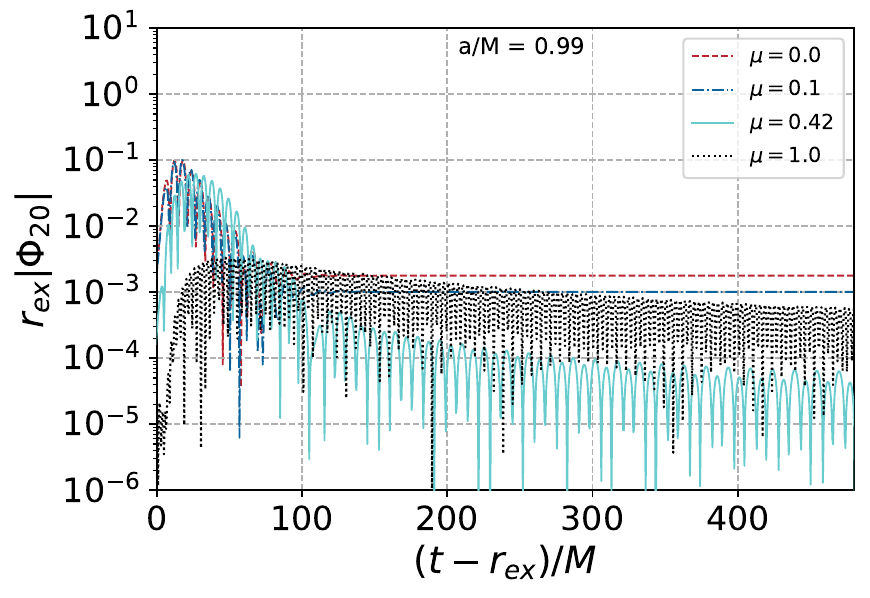}
    \includegraphics[width=0.325\textwidth]{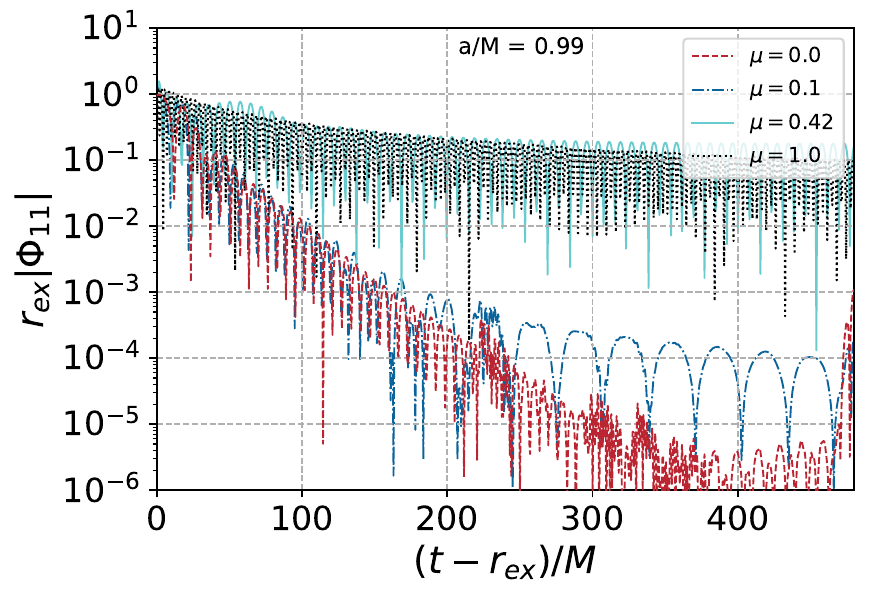}
\caption{\label{fig:fixed spin 0.99}
Same as Fig.~\ref{fig:fixed spin 0.0} but for a \bh{} with spin $a/{\rm\M} = 0.99$.}
\end{figure*}

We now turn to the time evolution of the scalar field's dominant multipoles, namely the 
monopole $\Phi_{00}$ and quadrupole $\Phi_{20}$ representing the Gauss--Bonnet hair,
and the dipole $\Phi_{11}$ 
representing the long-lived, massive \QBS{.}
Our results are displayed in Figs.~\ref{fig:fixed spin 0.0}, \ref{fig:fixed spin 0.3}, \ref{fig:fixed spin 0.7}, and \ref{fig:fixed spin 0.99},
where the left, middle, and right panels show the $\Phi_{00}$, $\Phi_{20}$, and $\Phi_{11}$ multipoles extracted at $\rex = 20 \rm\M$.
The figures present results for \bh{} spins $a/{\rm\M}=\{0.0, 0.3, 0.7, 0.99\}$, respectively.
The time axes are shifted by the extraction radius $(t-\rex)/\rm\M$ to account for the signal's travel time to the observer at $\rex$. 
We also rescale the multipoles by the extraction radius, $\rex \Phi_{l m}$, as the leading order fall-off for Gauss--Bonnet hair is $\propto r^{-1}$.

To cover a broad range of the parameter space, we consider a set of scalar masses
${\rm\M}\mu= \{0.0, 0.1, 0.42, 1.0\}$. 
To highlight some special cases, we also consider 
${\rm\M} \mu = \{0.187,0.6,0.8\}$ for \bh{} spin $a/{\rm\M}=0.7$;
see Table~\ref{tab:simulations_table}. 
The mass parameter ${\rm\M} \mu = 0.187$ corresponds to the fastest-growing \QBS{} of a massive scalar field 
for a \bh{} with spin $a/{\rm\M}=0.7$ in \GR{}~\cite{Dolan:2007mj},
while  ${\rm\M} \mu = \{0.6,0.8\}$ exhibit interesting features in the quadrupole.

The axisymetric multipoles are the leading order contributions to the scalar hair sourced by the Gauss--Bonnet invariant,
while the dipole represents the \QBS{} due to the scalar's mass.
In the following we analyze the impact of the mass term on each of these contributions separately. 

\subsubsection{Effect of the scalar mass on the Gauss--Bonnet hair}
 
In this section, we focus on the evolution of the scalar field's monopole $\Phi_{00}$ and quadrupole $\Phi_{20}$ displayed in the 
left and middle panels of Figs.~\ref{fig:fixed spin 0.0}, \ref{fig:fixed spin 0.3}, \ref{fig:fixed spin 0.7}, and \ref{fig:fixed spin 0.99} 
to determine how the mass parameter modifies the Gauss--Bonnet-sourced scalar hair.
In particular, the monopole $\Phi_{00}$ gives the leading contribution to the hair, while $\Phi_{20}$ captures the leading spin-induced quadrupole correction.
Although the perturbative solution given by Eqs.~\eqref{eq:sGB_hair_solution} is not used as initial data in this work,
we see that the massless field naturally evolves towards it and the massive field maintains some of its key features.
Thus, Eqs.~\eqref{eq:sGB_hair_solution} provide a useful framework to analyze the scalar profile.

{\bf{Schwarzschild background:}}
We start with the scalar's evolution around a nonrotating \bh{} displayed in  Fig.~\ref{fig:fixed spin 0.0}.
For the massless scalar, we see that the rescaled monopole $\rex\Phi_{00}$ (left panel) remains constant in time while its quadrupole $\rex\Phi_{20}$ (middle panel) is highly suppressed.
This behavior is consistent with the numerical evolution in Ref.~\cite{Benkel:2016rlz} and with the analytical expectation of Eqs.~\eqref{eq:sGB_hair_solution}-\eqref{eq:IDDilatonHair_varphi},
namely that the monopole decays as $\propto r^{-1}$ and gives the leading contribution to the Gauss--Bonnet hair, while the quadrupole is a spin-induced correction and therefore does not contribute.

As the mass parameter increases, the monopole starts oscillating while its amplitude is more and more reduced.
We also see that the monopole decays over time.
Its evolution is well approximated by an oscillating power-law
$\sim t^{-5/6}\sin(\mu t)$,
consistent with the universal, late-time power-law tails of massive fields;
see Eq.~\eqref{eq:MassivePowerlawTail}.
The quadrupole, $\Phi_{20}$, remains small.
Does the field's decay imply that the \bh{} looses the Gauss--Bonnet-sourced hair in the presence of a mass term?
The answer is no.
Instead, the monopole does remain constant in time close to the \bh{,} indicating the presence of stationary Gauss--Bonnet ``hair,''
and it oscillates outside this region.

{\bf{Kerr background:}}
We now turn to a rotating \bh{} background. 
In Figs.~\ref{fig:fixed spin 0.3},~\ref{fig:fixed spin 0.7}, and~\ref{fig:fixed spin 0.99}
we present the scalar's evolution on \bh{s} with spins $a/{\rm\M}=\{0.3, 0.7, 0.99\}$.
The observer is, again, located on a sphere with $\rex=20\M$.

We start with the monopole $\Phi_{00}$ displayed in the left panels of these figures.
For a massless scalar field, we find that its monopole scales as $\propto r^{-1}$ which agrees with the small-coupling, small-spin analytical approximation in Eq.~\eqref{eq:sGB_hair_Phi00}.
This behavior persists even for the highly spinning \bh{} with $a/{\rm\M}=0.99$ shown in Fig.~\ref{fig:fixed spin 0.99}.

As the mass parameter increases, the scalar field's monopole around rotating \bh{s} exhibits similar features as in the nonrotating case:
the monopole acquires oscillations with a frequency determined by the mass parameter,
its amplitude decreases monotonically with increasing mass,
and the waveform decays in time.
For  ${\rm{\M}}\mu=0.42$ and ${\rm{\M}}\mu=1.0$,
the decay is well described by an oscillating power-law
$\sim t^{-5/6}\sin(\mu t)$;
see Eq.~\eqref{eq:MassivePowerlawTail}.

Similar to the nonrotating case, the power-law decay does not imply the complete disappearance of the Gauss--Bonnet-sourced ``hair.''
Rather, the bulge of the scalar that corresponds to the ``hair'' is confined more closely to the rotating \bh{,} as shown in the spatial profile in Fig.~\ref{fig:profile_phi}.
This is further illustrated by the zoomed-in, two-dimensional snapshots of the scalar field in the bottom panels of Figs.~\ref{fig:xy_zoom_compare} and~\ref{fig:xz_zoom_compare}.
We also confirm that the  monopole extracted near the \bh{} horizon does indeed remain constant in time.

Next, we focus on the axisymmetric quadrupole $\Phi_{20}$ displayed in the middle panels of 
Figs.~\ref{fig:fixed spin 0.3}, \ref{fig:fixed spin 0.7}, and \ref{fig:fixed spin 0.99}.
In all cases, we observe an initial excitation in response to the perturbation due to the Gauss--Bonnet invariant.
This excitation rings down over a time $t\sim50...100\M$, before 
settling to its steady state.

For zero and small mass parameters $\rm{\M}\mu\lesssim 0.2$, the rescaled quadrupole becomes constant in time,
which is consistent with the spin-induced contribution to the Gauss--Bonnet hair.
In these cases, the amplitude of the 
quadrupole $|\Phi_{20}|$ remains small in comparison to that of the 
associated monopole and decreases as the mass parameter increases.

For larger masses, $\rm{\M}\mu\gtrsim0.42$,
the quadrupole's features are qualitatively different:
after the initial response and ringdown, the mode continues to oscillate with a frequency 
$\omega_{\rm{R}}\sim\mu$,
analogous to \QBS{s} described by Eq.~\eqref{eq:QBSfrequency}.  
However, the amplitude no longer depends monotonically on the mass.
We find that the field with $\rm{\M}\mu=1.0$ (dotted black) has a larger quadrupole amplitude than that of the field with $\rm{\M}\mu=0.42$ (solid cyan). 
This can be seen in the middle panels of 
Figs.~\ref{fig:fixed spin 0.3}, \ref{fig:fixed spin 0.7}, and \ref{fig:fixed spin 0.99} after $(t-\rex)\sim 100{\rm\M}$.

\begin{figure}[b]
    \centering
    \includegraphics[width=0.48\textwidth]{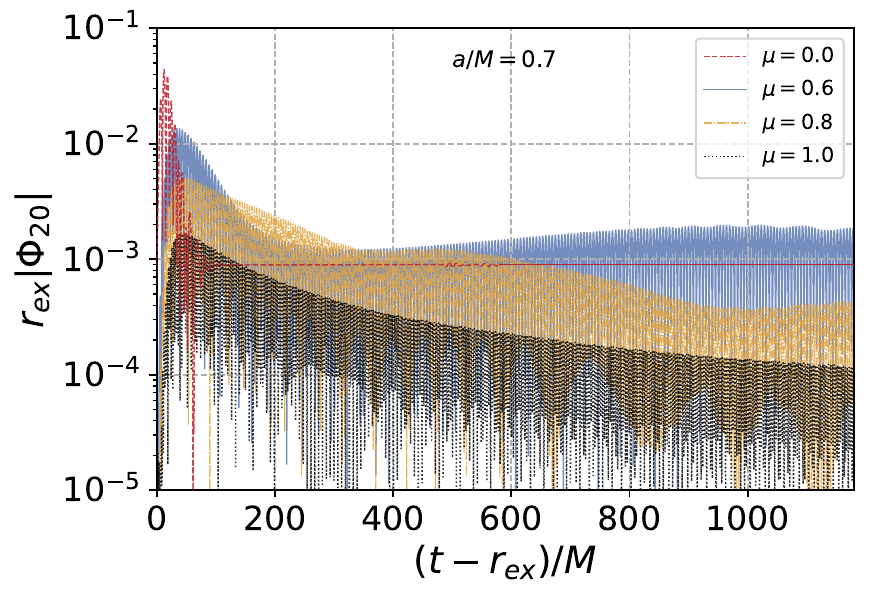}
    \caption{\label{fig:phi20_extra_masses}  
    Time evolution of the quadrupole,
    shifted in time and rescaled by the extraction radius $\rex=20{\rm\M}$,
    around a \bh{} of spin $a/{\rm\M}=0.7$.
    The plot extends the middle panel of Fig.~\ref{fig:fixed spin 0.7} with additional  parameters $\rm{\M}\mu=\{0.6,0.8\}$.
    For comparison, we display the massless field which settles to a constant in time (red dashed) and is extended artificially (solid red).
}
\end{figure}

To examine the mass dependence of the quadrupole more closely, we consider additional parameters $\rm{\M}\mu=\{0.6,0.8\}$ for the scalar evolving on a \bh{} with spin $a/{\rm\M}=0.7$.
The results are shown in Fig.~\ref{fig:phi20_extra_masses}
which extends the middle panel of Fig.~\ref{fig:fixed spin 0.7}.

Depending on the mass parameter, the quadrupole exhibits distinct features.
The massless field settles to a constant in time corresponding to the spin-induced contribution of the Gauss--Bonnet hair.
The ${\rm\M}\mu=0.6$ and ${\rm\M}\mu=0.8$ curves develop beating patterns, seen in the modulation of their amplitude envelopes.
Such beating patterns occur when two modes with similar oscillation frequencies,
like the fundamental and first overtone,
are excited, yielding periodic variations in the amplitude.
This is a general phenomenon well known in wave mechanics.
It has also been studied extensively in the context of \QBS{s} of massive fields around \bh{s} with generic initial data; see e.g. Refs.~\cite{Witek:2012tr,Barranco:2013rua,Okawa:2014nda,Sanchis-Gual:2014ewa}.
Finally, the curve for $\rm{\M}\mu=1.0$ exhibits an oscillating power-law decay $\sim t^{-5/6}\sin(\mu t)$,
which is consistent with the late time power-law tails of massive fields; see description around Eq.~\eqref{eq:MassivePowerlawTail}.

{\textbf{In summary}},
the mass term affects the leading-order contributions to the Gauss--Bonnet hair 
in two ways.
First, it induces oscillations in the monopole and quadrupole, with a frequency determined by the mass parameter, $\omega\sim\mu$,
similar to those of massive \QBS{s} and consistent with Eq.~\eqref{eq:QBSfrequency}.
Second, it affects the amplitudes of these multipoles.
In general, we find that increasing the mass parameter reduces the Gauss--Bonnet hair.
For small masses, the Gauss--Bonnet hair approximately retains its $\propto r^{-1}$ fall-off.
For large mass parameters, 
the modes are
well approximated by oscillating power-law tails 
$\propto t^{-5/6}\sin(\mu t)$.

In the case of intermediate masses, however, the monopole and quadrupole display different behaviors.
While the monopole
(always) decreases with increasing mass parameters, 
the quadrupole can be enhanced for some intermediate masses and exhibits beating patterns like those found for \QBS{s}. 
Therefore, the amplitude of the $\Phi_{20}$ mode depends more sensitively on the combination of scalar mass and \bh{} spin. 

The overall suppression of the field with increasing mass parameter
is consistent with previous numerical studies
showing that introducing a mass term reduces the scalar hair sourced by a curvature invariant~\cite{Richards:2023xsr,Doneva:2019vuh,vanGemeren:2024bzf}.

Finally, we also show that the field's decay far away from the \bh{} does not imply a loss of the Gauss--Bonnet hair.
Instead, the stationary component of the ``hair'' is localized closer to the \bh{,} before it transitions to the oscillating phase. 
The location of this transition depends inversely on the mass parameter.

\subsubsection{Dependence of the quasibound state on the scalar mass}
We now focus on the dipole $\Phi_{11}$ 
displayed in the right panels of Figs.~\ref{fig:fixed spin 0.0},~\ref{fig:fixed spin 0.3},~\ref{fig:fixed spin 0.7}, and~\ref{fig:fixed spin 0.99}. 
Unlike the axisymmetric modes discussed above, the dipole is not sourced by the Gauss--Bonnet invariant;
instead, it is excited by the initial $(l,m)=(1,1)$ perturbation of Eq.~\eqref{eq:initial-Gaussian11},
as is demonstrated in the bottom panel of Fig.~\ref{fig:initial_data_comparison}.

Across all four \bh{} spins, $a/{\rm\M}=\{0.0, 0.3, 0.7.0.99\}$, the  dipole shows a qualitatively similar behavior for a given mass parameter. 
As we vary the scalar's mass, we identify three distinct types of evolution.

\begin{figure*}[t]
    \centering
    \includegraphics[width=0.32\textwidth]{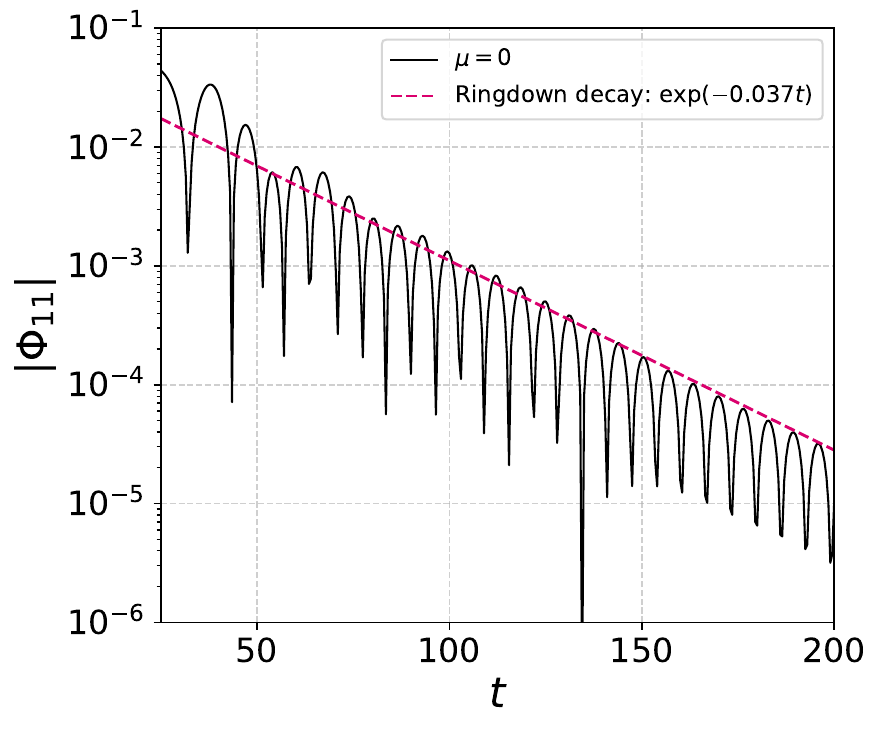}
    \includegraphics[width=0.32\textwidth]{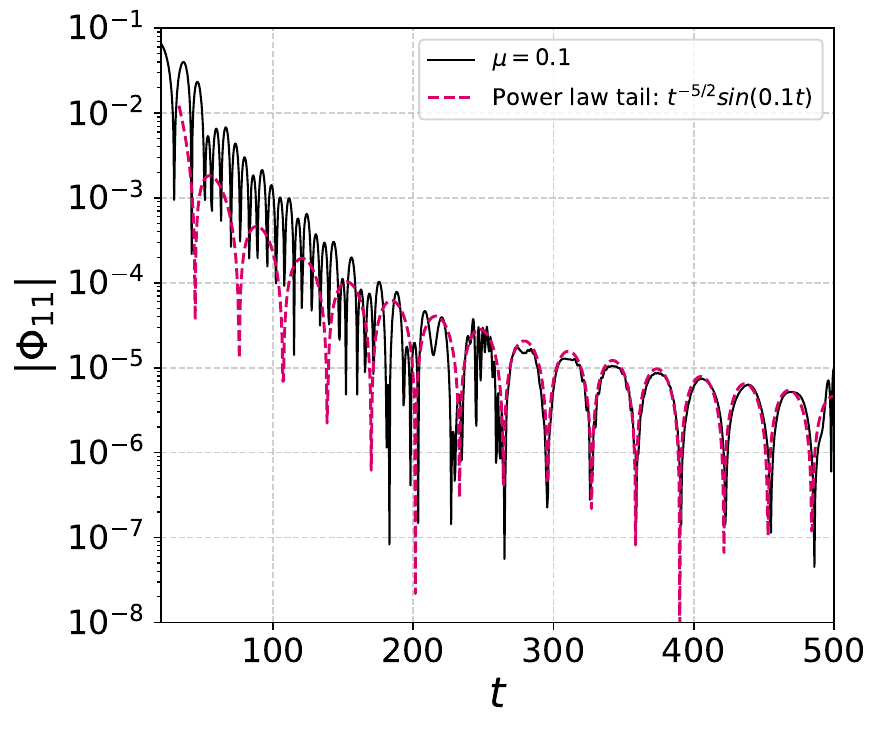}
    \includegraphics[width=0.32\textwidth]{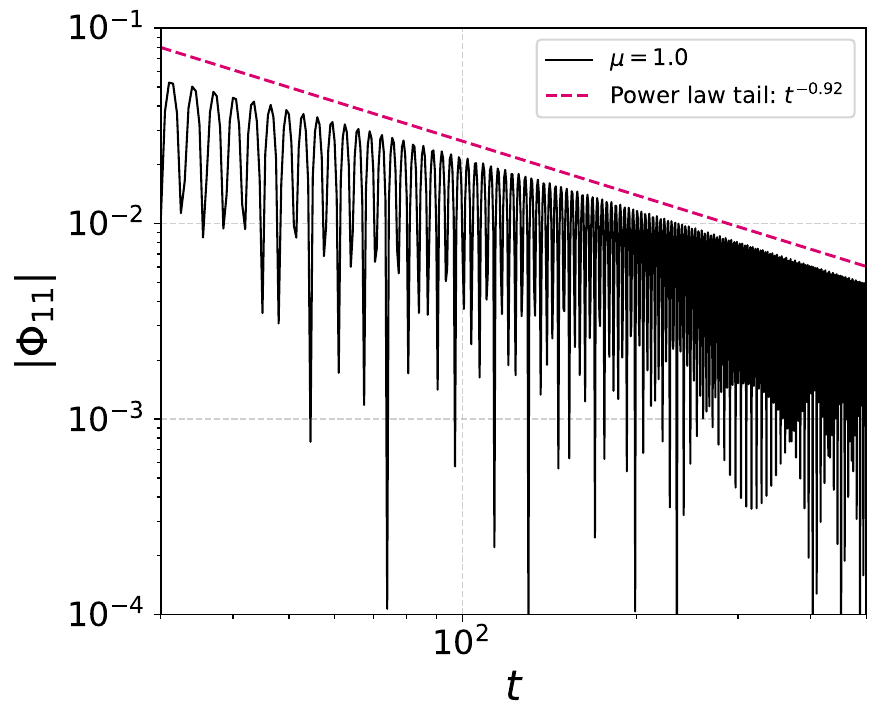}
    \caption{\label{fig:decay rates}
    Evolution of the real part of the $(l,m)=(1,1)$ scalar multipole around a \bh{} with spin $a/{\rm\M}=0.99$, extracted at $\rex=20\M$.
    We show the numerical data (solid black curves) together with a fit of the decay rates (dashed magenta curves).
    Left panel: massless field (${\rm\M}\mu=0$) fit with an exponentially decaying sinusoid describing a quasinormal mode ringdown.
    Middle panel: field with ${\rm\M}\mu=0.1$ fit with an oscillating, intermediate-time power-law tail $\sim t^{-5/2}\sin(\mu t)$.
    Right panel: field with ${\rm M}\mu=1.0$ fit with an oscillating  late time power law tail $\sim t^{-0.92}\sin(\mu t)$.}
\end{figure*}

{\textbf{Quasinormal mode ringdown:}}
The dipole of the massless scalar exhibits a quasinormal mode ringdown, i.e., an exponentially damped sinusoid whose oscillation frequency and decay rate depend on the \bh{} spin. 
We analyze the ringdown quantitatively in the left panel of Fig.~\ref{fig:decay rates}, where we show the real part of the dipole evolving on a \bh{} with spin $a/\rm{\M}=0.99$ and measured at $\rex=20\rm{\M}$.
We see that it follows the functional form of a ringdown, $\Phi\sim e^{i \omega t}$, with complex frequency $\omega = \omega_{\rm{R}} + i \omega_{\rm{I}}$.
We overlay the numerical data with a fit of the exponential decay
$\sim e^{\omega_{\rm{I}} t}$ and find $\rm{\M}\omega_{I}\approx-0.037$.
We fit the oscillation frequency of the numerical data and find $\rm{\M}\omega_{R}\approx 0.493$.
The estimates agree well, within $\lesssim 0.5\%$, with the frequency-domain computations of quasinormal mode  
frequencies in \GR{}~\cite{Berti:2025hly,BertiWebsiteQNMs}.
This is to be expected because the Gauss--Bonnet invariant only sources axisymmetric modes and leaves the dipole unaffected.

{\textbf{Quasibound states:}}
In the case of massive scalar fields, we observe long-lived modes whose 
oscillation frequencies are set by the scalar mass.
For intermediate mass parameters, the field's evolution is best described by a massive \QBS{;}
see  Sec.~\ref{sec:qbs_theory}.
In particular,  we include ${\rm\M}\mu=0.187$ for $a/{\rm\M}=0.7$ and ${\rm\M}\mu=0.42$ for $a/{\rm\M}=0.99$ for which the superradiant growth rate of the $l=m=1$ bound state would be largest; see Table~I of Ref.~\cite{Dolan:2007mj}.
However, even the largest growth rate is only about $\rm{\M}\omega_{I}\sim10^{-7}$, translating to instability timescales of at least $\sim10^{7}\rm{\M}$.
Thus, they are prohibitively long for our setup.
In our simulations we can only follow the early evolution of the \QBS{s}, not their superradiant growth.

{\textbf{Massive power-law tail:}}
For mass parameters below or above those of the \QBS{s},
the dipole is best described by an oscillating power-law.
We show this in detail in the middle and right panels of Fig.~\ref{fig:decay rates}.
Here, we display the real part of the dipole, extracted at $\rex=20\rm{\M}$, for a scalar with $\rm{\M}\mu=0.1$ (middle panel) and $\rm{\M}\mu=1.0$ (right panel)
evolved on a \bh{} with $a/\rm{\M}=0.99$.
We compare the numerical data (solid black) with fits (dashed magenta) to the power-law in  Eq.~\eqref{eq:MassivePowerlawTail}.

For  ${\rm\M}\mu=0.1$ (middle panel of Fig.~\ref{fig:decay rates}), 
the numerical data is best fit by
$\Phi_{11}\sim t^{-5/2}\sin(0.1t)$,
i.e., the frequency is determined by $\mu$ and the exponent is $p=-5/2$.
This corresponds to intermediate-time massive tails in \GR{} for which $p=-(l+3/2)$~\cite{Koyama:2001qw,Burko:2004jn,Konoplya:2006gq,Hod:1998ra}.

For ${\rm\M}\mu=1.0$ (right panel of Fig.~\ref{fig:decay rates}),
the decay is slower and is well approximated by 
$\Phi_{11}\sim t^{-5.5/6}\sin(t)$.
This fit agrees within $10\%$ with the universal, late-time power-law tail of massive fields in \GR{} given by 
$\sim t^{-5/6}\sin(\mu t)$~\cite{Koyama:2001ee,Shlapentokh-Rothman:2023yav}.
These comparisons demonstrate that the dipole's late time behavior is consistent with that of massive scalar dynamics known from \GR{.}

\subsection{Signatures of the nonminimal coupling to curvature}

\begin{figure*}[htb]
    \centering
    \includegraphics[width=0.49\textwidth]{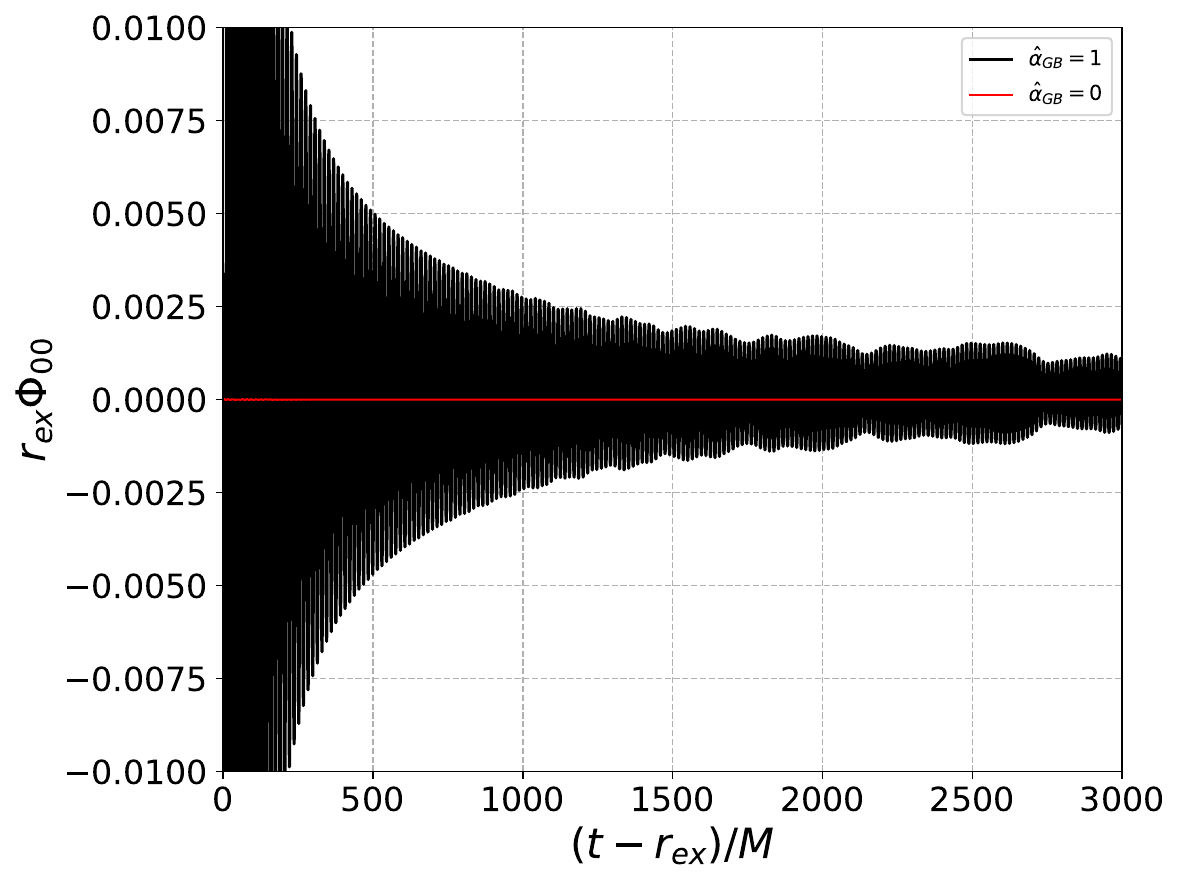}
    \includegraphics[width=0.49\textwidth]{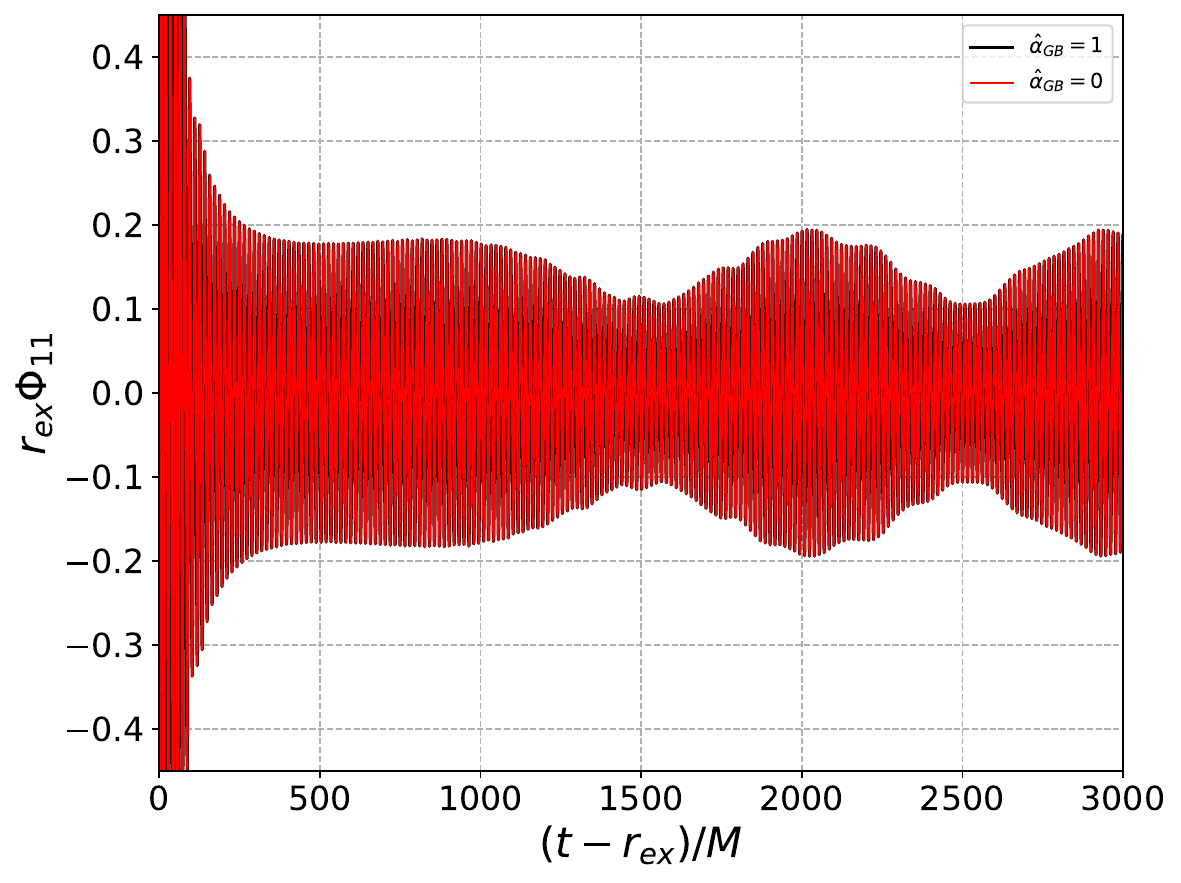}
    \caption{\label{fig:phi00 and phi11 modes- GR and sGB}
    Evolution of a massive scalar field with ${\rm\M}\mu=0.42$ around a \bh{} of spin $a/{\rm\M}=0.99$.
    We compare the field sourced by the Gauss--Bonnet invariant, $\hat{\alpha}_{\rm GB}=1$ (black curves), to that in \GR{}, $\hat{\alpha}_{\rm GB}=0$ (red curves).
    Left panel: $(l,m)=(0,0)$ multipole.
    Right panel: real part of the $(l,m)=(1,1)$ multipole.}  
\end{figure*}

In this section, we analyze the signatures of the Gauss--Bonnet invariant on the scalar field's dynamics
by comparing the evolution of
a minimally and a nonminimally coupled scalar field.
Therefore, we repeat the simulations of a massive scalar with $\M\mu=0.42$ evolving on a \bh{} with spin $a/\M=0.99$, and set the dimensionless coupling parameter to
$\hat{\alpha}_{\rm{GB}}=1$ for \sGB gravity and $\hat{\alpha}_{\rm{GB}}=0$ for \GR{;}
see simulations Nos. 18 and 19 in Table~\ref{tab:simulations_table}.

The results are shown in Fig.~\ref{fig:phi00 and phi11 modes- GR and sGB}, where we compare the evolution of $\rex\Phi_{00}$ (left panel) and $\rex\Phi_{11}$ (right panel). 
The monopole, $\Phi_{00}$, is excited when the coupling to the Gauss--Bonnet invariant is turned on.
This is expected since this mode is directly sourced by the curvature invariant.
Due to the mass term, the mode oscillates and decays far from the \bh{}.
When the coupling to the Gauss--Bonnet invariant is switched off, the monopole remains zero since it is not present in the initial data.

By contrast, the two $\Phi_{11}$ curves (right panel of Fig.~\ref{fig:phi00 and phi11 modes- GR and sGB})
closely overlap and differ by $\lesssim 1.56\times 10^{-5}$
(corresponding to a relative difference of $\lesssim 0.02\%$),
which is below our numerical error.
This suggests that, at the resolution considered here, the nonaxisymmetric $\Phi_{11}$ signal is not impacted
by the Gauss--Bonnet source. 
Instead, its late-time behavior is 
consistent with the massive scalar \QBS{.}

\subsection{Dependence on the black-hole spin}
In this section, we analyze the dependence of the massive \sGB{} scalar on the \bh{} spin.
As a concrete example, we consider the field with mass parameter ${\rm{\M}}\mu=0.42$ evolving on \bh{} backgrounds with spins $a/{\rm{\M}}=\{0,0.3,0.7,0.99\}$.
By varying the spin while keeping all other parameters fixed, we aim to isolate how rotation influences the scalar field dynamics in massive \sGB{} gravity.

\begin{figure*}[t]
    \centering
    \includegraphics[width=0.32\textwidth]{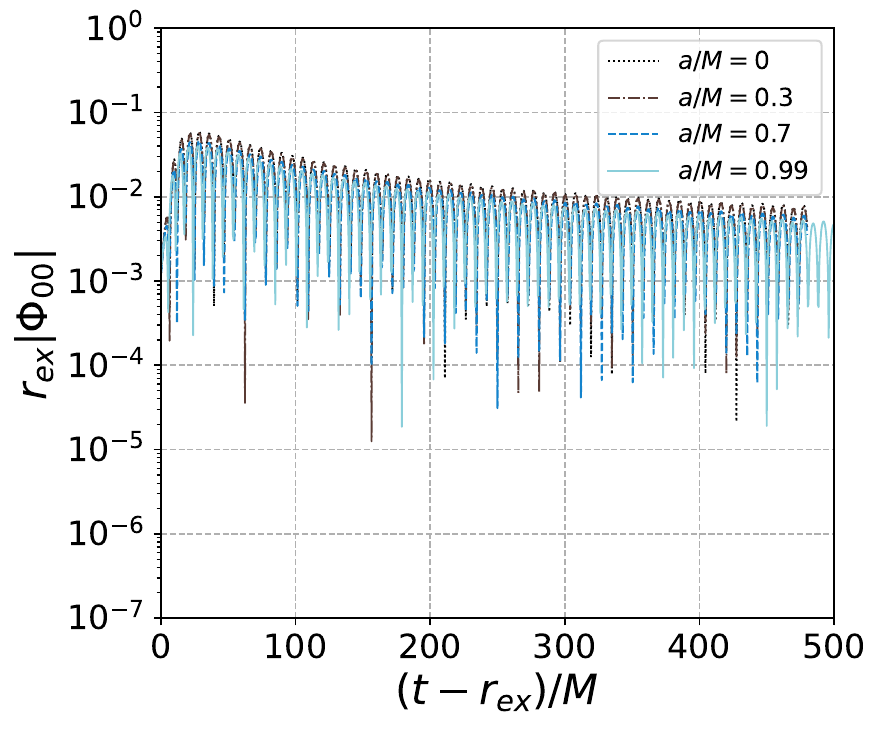}
    \includegraphics[width=0.32\textwidth]{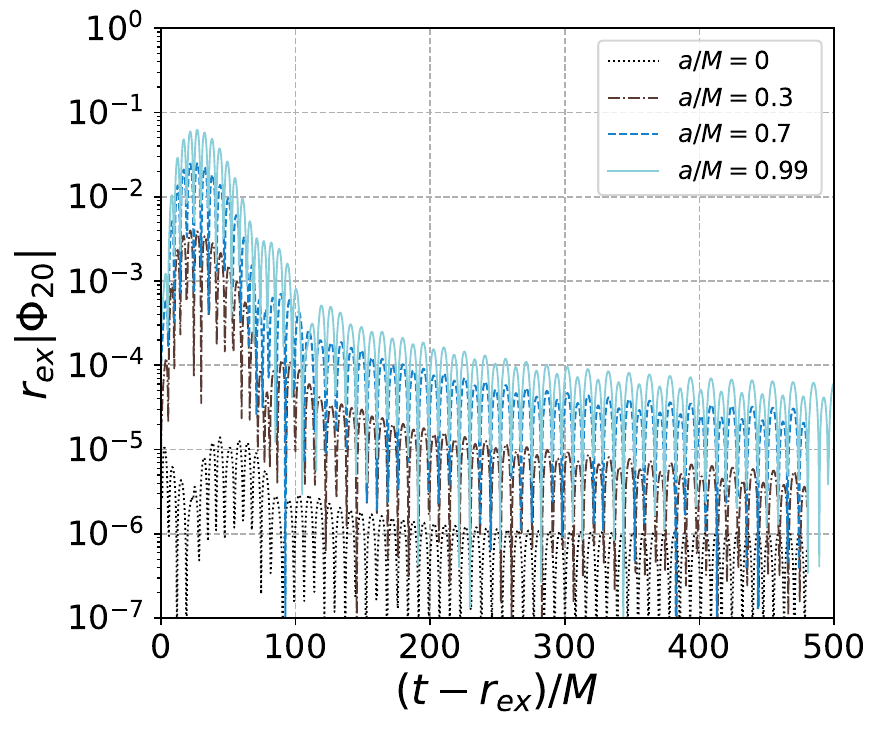}
    \includegraphics[width=0.32\textwidth]{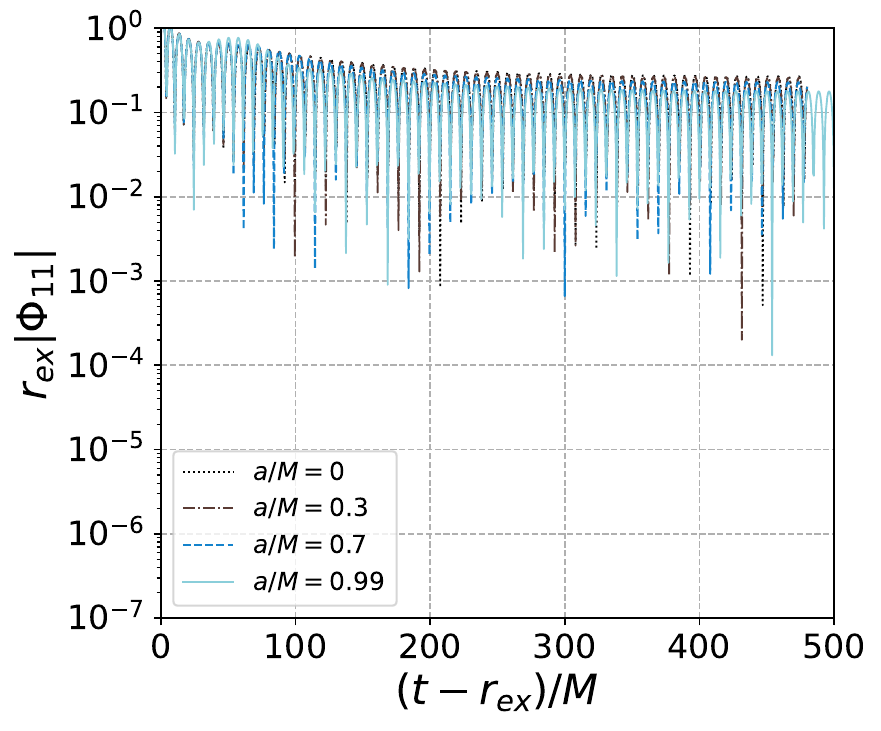}
    \caption{\label{fig:spin effects - fixed mu042}
    Time evolution of the scalar
    field with mass parameter ${\rm\M}\mu  = 0.42$ and different values of the \bh{} spin $a/{\rm\M}$.
    We display the real parts of the $(l,m)=(0,0)$ mode (left panel), the $(l,m)=(2,0)$ mode (middle panel) and the $(l,m)=(1,1)$ mode (right panel),
    shifted in time and rescaled by the extraction radius $\rex=20\M$.}
\end{figure*}

We summarize our results in Fig.~\ref{fig:spin effects - fixed mu042},
where we show the evolution of the $\Phi_{00}$ (left panel), $\Phi_{20}$ (middle panel), and $\Phi_{11}$ (right panel) multipoles extracted at $\rex=20\M$.
The monopole's amplitude (left panel) slightly decreases with increasing \bh{} spin,
as is expected from the approximate solution in Eq.~\eqref{eq:sGB_hair_Phi00}, namely $\Phi_{00} \sim \hat{\alpha}_{\rm{GB}}(\varphi_0-\chi^2\varphi_1+...)$ with $\chi = a/\M$.
This relation also indicates that the spin-dependent term is subdominant. 
The strongest spin dependence of the \sGB{} hair appears in its quadrupole $\rex\Phi_{20}$ (middle panel) whose amplitude increases substantially with the \bh{} spin.
This is consistent with the analytical solution in Eq.~\eqref{eq:sGB_hair_Phi20},
in which $\Phi_{20}$ first appears at order $\chi^2$ and therefore becomes more important as the \bh{} spin increases.
The magnitude of the dipole $\rex\Phi_{11}$ (right panel), corresponding to the massive \QBS{} mode, 
varies little with the spin in the early stages of the evolution that we consider here.
The late time growth that one might anticipate from the superradiant instability of massive scalars would take $\mathcal{O}(10^{5}{\rm\M})$ longer evolutions and are not studied in this work.

\section{Conclusion}
\label{sec:conclusion}

In this work we study the dynamics of a massive scalar field in \sGB gravity on fixed Kerr \bh{} backgrounds.
In particular, we perform a suite of time domain simulations, analyze the growth of the massive scalar hair in \sGB{} gravity, and determine its final steady-state.
We work in the decoupling approximation,
treating the scalar field as a perturbation that
evolves on a vacuum \bh{} spacetime without backreaction onto the metric. 
This allows us to isolate the effects of the scalar mass ${\rm\M}\mu$, the \bh{} spin $a/{\rm\M}$, and the coupling to the Gauss--Bonnet invariant on the scalar-field evolution. 

We first determine the dependence of the scalar's evolution on its initial profile by comparing
a dipolar Gaussian shell and a vanishing field.
The axisymmetric multipoles, $\Phi_{00}$ and $\Phi_{20}$, only differ during the initial transient and then approach the same end state.
This is because the axisymmetric modes are driven by the (same) Gauss--Bonnet invariant and, thus,  are insensitive to the initial data.
The dipole, $\Phi_{11}$, behaves differently;
not sourced  by the Gauss--Bonnet invariant, it is only excited through the initial Gaussian perturbation.

We analyze how the coupling to the Gauss--Bonnet invariant affects the evolution of the massive scalar by comparing simulations 
in \GR{} and \sGB{} gravity. 
The axisymmetric modes, corresponding to the \sGB{} hair, remain zero in \GR{} and are only sourced by the Gauss--Bonnet invariant. 
In contrast, the dipole is the same for both theories within numerical error. 
This supports the interpretation that the dipole is determined by the mass term
rather than the Gauss--Bonnet invariant.

The main focus of our study is the dependence of the field's evolution on its mass parameter
for a range of \bh{} spins.
Qualitatively, the mass-dependent features are the same for all \bh{} spin  parameters.

For massless scalar fields, we find that
the axisymmetric  modes approach the \sGB hair after a short initial transient.
The dipole undergoes a quasinormal mode ringdown that is consistent with the ringdown in \GR{}, i.e.,
it is unaffected by the coupling to the Gauss--Bonnet invariant
as may be 
expected from the symmetry of the curvature invariant.

For massive scalar fields, the Gauss--Bonnet hair
(represented by the axisymmetric modes)
has a stationary component that is confined to a region near the \bh{.}
Outside that region, the scalar oscillates with a frequency determined by the mass parameter.
The transition between the scalar bulge and its oscillatory phase gets closer and closer to the \bh{} as the mass parameter increases.
Furthermore, the scalar's amplitude is reduced with increasing scalar mass.

For a small mass, the monopole oscillates about the curve $\rex\Phi_{00}=$ const,
while the quadrupole remains at $\rex\Phi_{20}\approx$ const but with a smaller amplitude.
The dipole is best described by an intermediate-time, oscillating power-law tail.
Simulations of binary \bh{} mergers in massive \sGB{} gravity reveal a similar intermediate-time, oscillating power-law tail in the post merger phase; see e.g. Fig.~9 of Ref.~\cite{Shum:2026mgh}.

For intermediate scalar masses,
the multipoles exhibit a long-lived oscillatory signal that is well described by a \QBS{} that slowly decays~\footnote{Our simulations cannot cover the superradiant instability of massive fields that would require evolutions for $t\gtrsim10^{7}\M$.}.
For some mass parameters, we also observe beating patterns in the quadrupole, i.e., modulations of the waveform due to the superposition of closely spaced fundamental and overtone modes.

For high scalar masses, all multipoles exhibit a universal, late-time power-law tail
with the same fall-off and frequency as in \GR{.}
This is, in fact, quite interesting:
previously, late-time power-law tails were analyzed in \GR{,} where they were found to be universal across different \bh{} spacetimes
such as the Schwarzschild and Reissner-Nordstr\"{o}m solutions,
and for different types of massive fields, like scalar and Proca fields.
Our numerical results indicate that this universality 
extends beyond \GR{:}
the massive perturbations in \sGB{} gravity follow {\textit{the same}} universal, late-time power-law tail!

How universal is this behavior?
Inspecting our earlier work on massive scalar fields in dynamical Chern-Simons gravity~\cite{Richards:2023xsr},
and the work by Macedo~\cite{Macedo:2018txb},
the field seems to also exhibit an oscillating power-law with the same decay rate.
That is, both \GR{} and quadratic gravity theories give rise to the same, late-time decay of massive fields, $\Phi\propto t^{-5/6}\sin(\mu t)$, for sufficiently large mass parameter.
If there are modifications, they are within the numerical error of the simulations.
This behavior is quite different from the quasinormal mode ringdown, which sensitively depends on the underlying theory of gravity, \bh{} parameters and type of perturbation.
One may speculate that this is because modifications in quadratic gravity occur near the \bh{} where the curvature is high,
and affect the quasinormal modes,
while the modifications are negligible at large distances/late times where the tails are computed.

Understanding whether this universality extends to other effective field theories of gravity,
if it changes outside the decoupling approximation
and understanding, in a mathematically rigorous way, 
just how general it is, would be interesting future avenues to explore.

For completeness, we investigate the dependence of scalar field's hair formation and evolution on the \bh{} spin.
The amplitudes of the monopole and dipole slightly decrease with increasing spin.
In contrast, the quadrupole's amplitude strongly depends on the spin and can be enhanced by  more than an order of magnitude around rapidly rotating \bh{s}.
The oscillation frequency is set by the scalar mass, but the spin changes how strongly each mode is excited.

In conclusion, our results show that the combination of a Gauss--Bonnet curvature source and a scalar mass produces distinct scalar-field dynamics.
The Gauss--Bonnet invariant sources the axisymmetric scalar field, the mass term yields long lived oscillations, and the \bh{} spin changes the relative strength of the extracted modes. 
Together, these effects influence
the formation of massive scalar hair in \sGB{} gravity.

A natural next step, outside the realm of numerical relativity, is to investigate the superradiant instability in massive \sGB{} gravity and find the relevant growth rates.
Massive scalar fields are also motivated by ultralight bosonic dark matter, where the scalar Compton wavelength can be comparable to astrophysical \bh{} scales.
In that case, scalar clouds or long-lived \QBS{s} around \bh{s} may affect the late time dynamics of the system. The observational consequences of massive scalar hair therefore remain an important question.
Another interesting direction is to understand how these massive scalar hair solutions fit into a broader astrophysical setting. 
For example, recent work shows that scalar hair in linearly coupled \sGB gravity can be strongly affected by the presence of a cosmological horizon~\cite{Babichev:2024txe}.

Together, these directions help connect the scalar field dynamics studied here to the larger question of whether massive scalar hair can be relevant for \bh{} astrophysics and tests of gravity beyond \GR{.}

\acknowledgements
We thank
C.~-~H.~Cheng, A.~Dima and H.~O.~Silva,
for insightful discussions and comments.
The authors acknowledge support provided by the National Science Foundation under NSF Award
No.~OAC-2411068 and No.~PHY-2409726.
CR acknowledges support from the ICASU-Physics Fellowship and the Drickamer Research Fellowship.
We acknowledge the Texas Advanced Computing Center (TACC) at the University of Texas at Austin for providing HPC resources on Frontera via allocation PHY22041.
This work used Delta at NCSA through allocations 
PHY260080 and PHY250325,
and Expanse through allocation PHY250325
from the Advanced Cyberinfrastructure Coordination Ecosystem: Services and Support (ACCESS) program, which is supported by U.S. National Science Foundation grants No. 2138259, 2138286, 2138307, 2137603, and 2138296~\cite{ACCESS}. 
This research used resources provided by the Delta research computing project, which is supported by the NSF Award No. OAC-2005572 and the State of Illinois. 
This research was supported in part by the Illinois Computes project which is supported by the University of Illinois Urbana-Champaign and the University of Illinois System.
This work made use of the Illinois Campus Cluster, a computing resource that is operated by the Illinois Campus Cluster Program (ICCP) in conjunction with the National Center for Supercomputing Applications (NCSA) and which is supported by funds from the University of Illinois Urbana-Champaign. 

This work used the open-source softwares \textsc{xTensor}~\cite{xact_url}, the \ETK~\cite{steven_r_brandt_2026_21298233, Loffler:2011ay,Zilhao:2013hia}
\Canuda~\cite{witek_helvi_2023_7791842}, and kuibit~\cite{Bozzola:2021hus}.

\bibliographystyle{apsrev4-2}
\bibliography{Refs_sGB,Refs_sGB_web}

\end{document}